\documentclass[twocolumn,preprintnumbers,amsmath,amssymb,amsfonts,final,a4paper,aps,citeautoscript,nofootinbib,prb,superscriptaddress,longbibliography]{revtex4-2}
\usepackage{graphicx}
\usepackage{tabularx}
\usepackage[caption=false]{subfig}
\usepackage{amsmath,amssymb,amsfonts,pifont,fancybox,float,mathtools}
\usepackage{graphicx}
\usepackage{epsfig}
\usepackage{times}
\usepackage{color}
\usepackage[pdftex,dvipsnames]{xcolor}
\usepackage[colorlinks,bookmarks=true,citecolor=blue,linkcolor=blue,urlcolor=blue, breaklinks=true]{hyperref}
\usepackage{simplewick}
\usepackage[latin1]{inputenc}
\usepackage{mathrsfs}
\usepackage[vcentermath]{youngtab}
\usepackage{braket}
\usepackage{physics}

\newcommand{\be}{\mathrm{e}}
\newcommand{\SO}{\mathrm{SO}}
\newcommand{\U}{\mathrm{U}}
\newcommand{\SU}{\mathrm{SU}}
\newcommand{\PSO}{\mathrm{PSO}}
\newcommand{\PSU}{\mathrm{PSU}}
\newcommand{\Spin}{\mathrm{Spin}}
\usepackage{epstopdf}
\graphicspath{{./figures/}}

\begin{document}

\title{Phase diagram of the {\boldmath{$\SU(4)$}} bilinear-biquadratic Hida spin chain}
\author{S. Capponi}
\affiliation{
  Univ Toulouse, CNRS, Laboratoire de Physique Th\'eorique, Toulouse, France.}
\author{P. Lecheminant}
\affiliation{Laboratoire de Physique Th\'eorique et
 Mod\'elisation, CNRS, CY Cergy Paris Universit\'e,
95302 Cergy-Pontoise Cedex, France.}
\author{K. Totsuka}
\affiliation{Center for Gravitational Physics and Quantum Information,
Yukawa Institute for Theoretical Physics, Kyoto University, Kyoto 606-8502, Japan.}
\date{\today}

\begin{abstract}
The global phase diagram of the bond-alternating $\SU(4)$ bilinear-biquadratic spin chain is mapped out using complementary theoretical and numerical approaches.  The model  generalizes the Hida construction of the Haldane phase to a $\PSU(4)$ symmetry protected topological (SPT) phase, whose edge states transform in the self-conjugate  {\bf 6}  representation of the $\SU(4)$ group. We find that the quantum phase transition between this SPT phase and a trivial singlet phase is generically of first-order, becoming only continuous at a special integrable point characterized by an $\SU(4)_1$ quantum criticality. The phase diagram is particularly rich, featuring  a two-fold degenerate fully gapped $\mathcal{C}$-breaking phase that  spontaneously breaks the charge-conjugation symmetry $\mathcal{C}$. It is argued that the two ground states correspond to the two remaining $\PSU(4)$ SPT phases, whose left and right edge states are interchanged by the charge conjugation symmetry $\mathcal{C}$. The resulting Hida construction thus provides a unified description of all $\PSU(4)$  SPT phases allowed by the group-cohomology classification.
\end{abstract}

\maketitle
\section{Introduction}
\label{sec:intro}

Symmetry-protected topological (SPT) phases have attracted considerable interest as a new class of exotic quantum phases of matter. They are short-range entangled phases that exhibit no local order and support characteristic fractionalized edge
excitations \cite{Senthil-15,Wen-RMP-17}. As long as the protecting symmetry is preserved, these phases cannot be adiabatically connected to a featureless trivial gapped phase.

The Haldane phase of the spin-1 Heisenberg spin chain is the paradigmatic example of a one-dimensional (1D) interacting SPT, characterized by a bulk Haldane gap and fractionalized spin-1/2 edge excitations  \cite{Haldane-PLA-83,Haldane-PRL-83,Haldane-Novel-lec-17}. The Affleck-Kennedy-Lieb-Tasaki (AKLT) construction \cite{Affleck-K-L-T-87,Affleck-K-L-T-88} provides a simple and intuitive description of the key properties of the Haldane phase. The AKLT state is the exact ground state of a spin-1 Heisenberg chain model with a fine-tuned biquadratic interaction. In this construction, each physical spin 1 is represented by two virtual spin-1/2 degrees of freedom, which form maximally entangled singlets on bonds between neighboring sites. For an open chain, this singlet-bond structure leaves one unpaired virtual spin-1/2  at each end of the chain, providing  a simple description of the characteristic spin-1/2 edge states of the Haldane phase \cite{Hagiwara-K-A-H-R-90}. Furthermore, the Haldane gap can be understood intuitively within the AKLT picture as the energy cost of creating a magnetic excitation by promoting a singlet bond to a triplet state. The AKLT construction has paved the way for the modern formulation of quantum systems in terms of matrix product states (MPS) and the description of the topological phases (see  for instance  Ref. \onlinecite{DeCuiper-W-V-26} for a recent review).

An alternative approach for describing an SPT phase is to construct a lattice Hamiltonian with the same protecting symmetry but formulated directly in terms of the fractionalized degrees of freedom corresponding to the edge states of the targeted SPT phase. In a strong-coupling regime of the model, the fractionalized degrees of freedom become confined, giving rise to the original local degrees of freedom of the SPT phase.  The lattice model defined in terms of the edge degrees of freedom thus provides a framework for directly investigating both the main properties of the SPT phase and its stability.

\begin{figure}[htb]
\begin{center}
\includegraphics[width=\linewidth,clip]{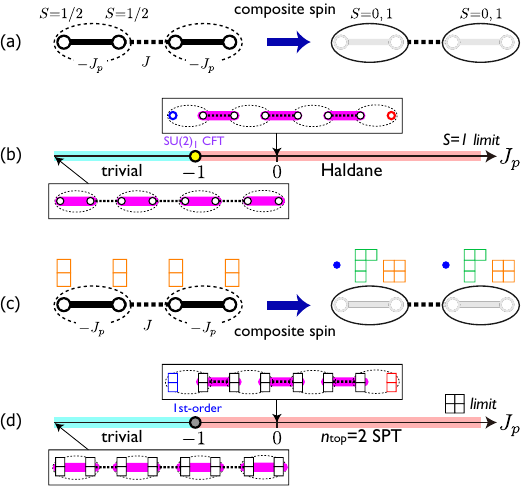}
\end{center}
\caption{The Hida construction: (a) the original one in Ref.~\cite{Hida-92}, (b) the corresponding phase diagram, (c) the one considered in this paper,
and (d) the phase diagram along the Heisenberg line ($\theta=0$; see Fig.~\ref{fig:dmrg_phasediag}).
In (a), the two spin-$1/2$s on the $J_{p}$ bond are grouped to form a composite spin $S=0$ or $1$ on a super-site,
allowing for topological phases protected by on-site $\SO(3)$ symmetry.
When $J_{p}=0$, the ground state is a product of singlets on $J$-bonds which is nothing but the fixed-point form of the Haldane state,
while when $- J_{p} \gg J$, spins are quenched locally and a trivial ground state without edge states is realized [see (b)].
Similarly, two six-state ``spins'' in (c) are grouped to form a new local spin transforming linearly under $\PSU(4)$,
thereby opening the possibility of various SPT phases.  When singlets are formed on the $J$ (respectively $J_{p}$) bonds, the system is regarded as in
the $n_{\text{top}}=2$ SPT (respectively a trivial) phase [(d)].
\label{fig:Hida}}
\end{figure}

In the context of the Haldane phase, Hida \cite{Hida-92} has introduced such a construction by considering an alternating spin-1/2 Heisenberg chain [see Fig.~\ref{fig:Hida}(a)]:
\begin{equation}
\mathcal{H}_{\text{Hida}}
=  - J_p \sum_{i} \mathbf{S}_{2i-1}{\cdot} \mathbf{S}_{2i}  + J \sum_{i} \mathbf{S}_{2i}{\cdot} \mathbf{S}_{2i+1}   ,
\label{eqn:original-Hida-ham}
\end{equation}
with $J>0$ and $\mathbf{S}_{i}$ stands for a spin-1/2 operator at the site $i$.
When $J_p/J \rightarrow \infty$ (respectively
$J_p/J \rightarrow  - \infty$), a pair of spins on each $J_p$ bond forms an $S=1$ (respectively $S=0$) composite spin that transforms linearly under $\SO(3)$.
The weak bonds $J$ then couple these composite spins.  The model \eqref{eqn:original-Hida-ham} thus interpolates between the spin-1 Heisenberg chain in the limit $J_p/J \rightarrow \infty$ and a trivial singlet state when $J_p/J \rightarrow - \infty$. By decreasing $J_p$ at fixed $J$, one can investigate the stability of the Haldane SPT phase.
The numerical analysis of Ref.~\cite{Hida-92} shows that the Haldane phase extends
beyond the decoupling point ($J_{p}=0$), where the ground state is a product of local singlets on the $J$-bonds, and persists down to the limit of the uniform spin-1/2 antiferromagnetic Heisenberg chain ($J_p=-J$) where a continuous quantum phase transition takes place to a trivial singlet phase [see Fig.~\ref{fig:Hida}(b)].
Interestingly, the Hida construction not only gives an intuitive understanding of the Haldane state but also allows one to determine the nature of the quantum phase transition, which, by construction, must share the same quantum criticality with the spin-1/2 Heisenberg chain, i.e., the $c=1$ $\SU(2)_1$ universality.
Note that the situation very much resembles that in the Kitaev construction \cite{kitaev-majorana-01}.

In this paper, we extend the Hida construction to 1D SPT phases protected by $\PSU(4) \cong \SU(4)/\mathbb{Z}_{4}$ symmetry larger than $\SO(3)$.
According to the group-cohomology classification of SPT phases protected by on-site Lie-group symmetries \cite{Duivenvoorden-Q-13},
three nontrivial SPT phases are expected for $\PSU(4)$-symmetric systems.
Their edge states are labeled by the inequivalent projective representations of $\PSU(4)$,
that are conveniently characterized by a $\mathbb{Z}_{4}$ topological index $n_{\text{top}} = n_{\text{Y}} \; ( \mathrm{mod} \; 4)$,
with $n_{\text{Y}}$ being the number of boxes in the Young diagram associated with the representation
of the boundary spins \cite{Duivenvoorden-Q-13,Capponi-L-T-16}.
When $n_{\text{top}} =1, 3$ the underlying SPT phases are chiral and exist in pairs. In one phase, the left and right edge states transform, respectively, in the ${\bf 4}$ representation of SU(4) and its conjugate ${\bar {\bf 4}}$, and vice versa in
the other \cite{Rachel-S-S-T-G-10,Morimoto-U-M-F-14,Roy-Q-18,Ueda-M-M-18,Fromholz-C-L-P-T-19,Capponi-F-L-T-20}.
In Ref.~\onlinecite{Capponi-D-L-T-V-25}, a Hida-like construction for these chiral SPTs phase has been proposed by considering a modulated $\SU(4)$ Heisenberg spin chain.

Here, we focus particularly on the $n_{\text{top}} = 2$ case where the edge states of the non-degenerate SPT phase belong
to the fully antisymmetric self-conjugate representation ${\bf 6}$ (${\tiny \yng(1,1)}$) of $\SU(4)$.
Since the corresponding SPT phase is not chiral, one can directly generalize the Hida construction \eqref{eqn:original-Hida-ham} for the Haldane phase to the $n_{\text{top}} = 2$ $\PSU(4)$ SPT phase [see Figs.~\ref{fig:Hida}(c) and (d)].

\begin{figure}[H]
\begin{center}
\includegraphics[width=\linewidth,clip]{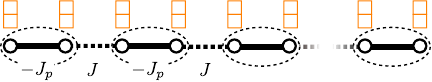}
\end{center}
\caption{The bilinear-biquadratic Hamiltonian \eqref{eqn:Hida-2site} on a dimerized lattice.
The interaction $J$ is fixed to positive ($J=1$ for simplicity) and $J_{p}$ varies from $-\infty$ to $+\infty$.
Each pair of spins on the $J_{p}$ bond are grouped to define a super-site.
\label{fig:Hida-BLBQ}}
\end{figure}

In Refs.~\cite{Nonne-M-C-L-T-13,Bois-C-L-M-T-15}, we have shown that the $\PSU(4)$ Heisenberg spin chain with local
spins in the 20-dimensional representation (${\tiny \yng(2,2)}$) of $\SU(4)$ realizes this SPT phase.
However, one may wonder whether this SPT phase can be constructed, in the same spirit as Ref.~\cite{Hida-92}, directly from an $\SU(4)$ spin chain with local spins in the ${\bf 6}$ representation, which we expect for the edge state of the $n_{\text{top}} = 2$ $\PSU(4)$ SPT phase. To clarify this point, we generalize the model \eqref{eqn:original-Hida-ham} by replacing the ordinary spin-exchange interaction with the bilinear-biquadratic (BLBQ) one\footnote{%
As $\sum_{A=1}^{15} S^{A}_{i}S^{A}_{i+1}$ takes three different values $-5$, $-1$, and $1$, $(X+5)(X+1)(X-1)=0$ holds identically. Therefore, $h_{i}(\theta)$
is the most general $\SU(4)$-symmetric two-site interaction allowed for our local spins.}
\begin{equation}
h_{i}(\theta) = \cos \theta \left(\sum_{A=1}^{15} S^{A}_{i}  S^{A}_{i+1} \right) + \frac{\sin\theta}{4} \left(\sum_{A=1}^{15} S^{A}_{i}  S^{A}_{i+1} \right)^2  \; ,
\label{eqn:Hida-2site}
\end{equation}
and consider the following model (see Fig.~\ref{fig:Hida-BLBQ}):
\begin{equation}
{\cal H}_{\text{BLBQ}}
=  - J_p \sum_{i} h_{2i-1}(\theta)  + J \sum_{i}h_{2i }(\theta) \; .
\label{eqn:BLBQ-Hida-ham}
\end{equation}
Here $S^{A}_{i}$ ($A=1, \ldots, 15$) denote the $\SU(4)$ spin operators
on the $i$ th site which transform in the self-conjugate fully antisymmetric irrep ${\bf 6}$ (${\tiny \yng(1,1)}$) of  the $\SU(4)$ group, and are normalized as: $\mathrm{Tr}(S_{i}^{A} S_{j}^{B}) = 2 \delta_{ij} \delta^{AB}$.\footnote{%
This normalization is the same as the one used in Ref.~\onlinecite{Affleck-A-M-R-91} and corresponds to setting
$\text{Tr}[S^{A} S^{B}]= \delta^{AB}$ for the defining representation $\mathbf{4}$.}
In what follows, we will only consider the case $J>0$ and set $J=1$ for simplicity, while $J_{p}$ can vary from $-\infty$ to $+\infty$.   When $J_p = -J$, the model \eqref{eqn:Hida-2site} reduces to the one first introduced in Ref.~\onlinecite{Affleck-A-M-R-91}. In particular, a dimerized and a $\mathcal{C}$-breaking phase have been predicted by varying $\theta$ along the uniform line with $J_p = -J$, the latter of which is a two-fold degenerate fully gapped phase spontaneously breaking the charge conjugation symmetry $\mathcal{C}$ (see Fig.~\ref{fig:AAMR-on-Hida}).

As is shown  in Fig.~\ref{fig:Hida}(c), the composite spins formed on the $J_p$ bonds belong to one of the three irreps of $\SU(4)$: the singlet ($\bullet$),  the 20-dimensional representation ($\mathbf{20}$; ${\tiny \yng(2,2)}$), and the adjoint representation (${\tiny \yng(2,1,1)}$). When $\theta=0$, the first two, i.e., singlet and $\mathbf{20}$, are selected in the limits $J_p/J \rightarrow - \infty$ and $J_p/J \rightarrow   \infty$, respectively.   The pure bilinear model (\ref{eqn:BLBQ-Hida-ham}) with $\theta=0$ thus interpolates between the $\PSU(4)$  Heisenberg chain with ${\tiny \yng(2,2)}$ spins in the limit $J_p/J \rightarrow \infty$ and a trivial singlet state as $J_p/J \rightarrow - \infty$. This construction provides a natural generalization of  Hida's approach to study the $n_{\text{top}} = 2$ $\PSU(4)$ SPT phase.

One of the merits of using the Hamiltonian \eqref{eqn:BLBQ-Hida-ham} is that by varying $\theta$, we can realize three different composite spins
and play with the Hida construction of other SPT phases than the $n_{\text{top}}=2$ one described above without changing the local spins (in $\mathbf{6}$).
Interestingly, when $\theta \ne 0$, the biquadratic interaction allows  the adjoint irrep ($\mathbf{15}$) to be selected on $J_p$ bonds, opening up the possibility of realizing the two remaining $n_{\text{top}} = 1,3$ $\PSU(4)$ SPTs in the phase diagram of model (\ref{eqn:BLBQ-Hida-ham}) \cite{Morimoto-U-M-F-14}.

In this paper,  we map out the zero-temperature phase diagram of model (\ref{eqn:BLBQ-Hida-ham}) using complementary analytical and numerical approaches. Strong-coupling arguments and field-theoretical methods are used to investigate selected lines or integrable points, identified by fine-tuning $J_p$ and $\theta$. Complementing these analyses, infinite
density matrix renormalization group (iDMRG) calculations with explicit implementation of the full $\SU(4)$ symmetry \cite{McCulloch2008,Vanderstraeten2019} allows us to determine the global phase diagram of the model,  which exhibits a rich variety of phases (see Figs.~\ref{fig:PhaseDiag-BLBQ} and \ref{fig:dmrg_phasediag}).

The $n_{\text{top}} = 2$ $\PSU(4)$ SPT phase occupies a large region of the phase diagram (see the region of Fig.~\ref{fig:dmrg_phasediag} shown in violet).  In contrast to the situation in the $S=1/2$ Hida model, the quantum phase transition between this SPT phase and the trivial singlet one is found to be generically first-order, except at the special Reshetikhin point ($J_p = -J$ and $\theta= \theta_{\text{R}}$) \cite{Reshetikhin-85}, where it becomes continuous and belongs to the $\SU(4)_1$ universality class.

The other two $\PSU(4)$ SPT phases, with $n_{\text{top}} = 1,3$, are chiral in nature (i.e., break parity) and two-fold degenerate.  It will be shown that they can be identified as the two ground states of the  $\mathcal{C}$-breaking phase when $J_p \ne -J$ within a finite window of $\theta$ (see the red region in Fig.~\ref{fig:dmrg_phasediag}).  The quantum phase transitions from the $n_{\text{top}} = 1,3$ $\PSU(4)$ SPT phases to the trivial one and to the $n_{\text{top}} = 2$ one are found to be of first-order (see Fig.~\ref{fig:PhaseDiag-EFT}).
In this respect, we find that all the four classes of $\PSU(4)$ SPT phases allowed by the group-cohomology classification
are realized in a single BLBQ model \eqref{eqn:BLBQ-Hida-ham} even though the lattice spins are fixed to the $\mathbf{6}$ irrep of SU(4).

The remainder of the paper is organized as follows. In Sec. \ref{sec:strongcoupling}, we discuss the symmetries
of the lattice model (\ref{eqn:BLBQ-Hida-ham}), along with its  known phases and special points or highly-symmetric lines, to provide an overview of its phase structure. The field theoretical analysis is presented in Sec. \ref{sec:weakcoupling} by considering two integrable points along the uniform line $J_p =-J$: the Reshetikhin and $\SU(6)$ Sutherland points
\cite{Reshetikhin-85,Sutherland-75}. The results of our extensive iDMRG calculations are described in
Sec. \ref{sec:dmrg}.  Finally, a summary of the main results is given in Sec. \ref{sec:conclusion} together with
two Appendices.

\section{Symmetries and phases}
\label{sec:strongcoupling}
In this section, we first discuss the symmetries of the model (\ref{eqn:BLBQ-Hida-ham}), focusing in particular on the
subtle identification of the protecting symmetry for the possible SPT phases. Based on the analysis of the two-site Hamiltonian \eqref{eqn:Hida-2site} and on  the results known so far, we then consider various phases that can be stabilized
and propose a preliminary global phase diagram of the model (see Fig.~\ref{fig:PhaseDiag-BLBQ}).

\subsection{Symmetries}
\label{sec:symmetries}
\subsubsection{On-site symmetries}
\label{sec:on-site-sym}
When we identify the SPT phases protected by on-site symmetries, it is important that the physical degrees of freedom must transform {\em linearly} under the symmetries.
As the  6-dimensional representation (${\tiny \yng(1,1)}$) of $\SU(4)$ can be viewed as a linear (vector) representation of $\mathrm{SO}(6)$
[note the accidental isomorphism $\mathrm{SO}(6) \cong \mathrm{SU}(4)/\mathbb{Z}_{2}$], we may naturally identify the on-site symmetry of the system
as $\mathrm{SO}(6)$ since it is the minimal symmetry group for which the 6-dimensional representation is a linear representation.\footnote{%
Note that the representation $\mathbf{6}$ (${\tiny \yng(1,1)}$) under which the local spin transforms is {\em not} a linear representation of P$\SU(4)$ $\cong \mathrm{PSO}(6)\cong  \mathrm{SO}(6)/\mathbb{Z}_{2}$, whereas it is a linear (vector) representation of $\mathrm{SO}(6)$.
Therefore, the on-site symmetry is $\SO(6)$ rather than $\PSU(4) \cong \mathrm{SU}(4)/\mathbb{Z}_{4}$ as long as we consider the ``on-site symmetry''
in the usual sense.}
As the second cohomology group $H^{2}(\mathrm{SO}(6), \mathrm{U}(1)) \cong \mathbb{Z}_{2}$,
 one expects only two stable phases (one trivial and one topological) in the presence of the on-site $\mathrm{SO}(6)$
symmetry \cite{Duivenvoorden-Q-13}.

However, this is not the only possible way to define the SPT phases of the problem.  One can exploit the natural two-site
unit cell of the model \eqref{eqn:BLBQ-Hida-ham} [see Fig.~\ref{fig:Hida}(c)] to define a ``super-site'', since the Hamiltonian  for $J_{\text{p}} \ne -1$  is invariant under translation by two sites and not by a site. If we identify the physical degrees of freedom as sitting on each super-site indicated by the dashed circles (the $J_{p}$ bonds) in Fig.~\ref{fig:Hida-BLBQ}, the ``composite-spin'' on each super-site can take the following three representations [see Fig.~\ref{fig:Hida}(c)]:
\begin{equation}
{\tiny \yng(1,1)} \otimes {\tiny \yng(1,1)} \; \cong \; \bullet \oplus {\tiny \yng(2,1,1)} \oplus {\tiny \yng(2,2)}  \; .
\label{decomp}
\end{equation}
As the three representations appearing on the right-hand side are all linear in $\PSU(4)$,
we can also consider $\PSU(4)  \cong \PSO(6)$ as the on-site symmetry when $J_{p} \ne -1$.\footnote{%
This is a generalization of the protecting $\mathrm{SO}(3)  \cong \PSU(2)$ symmetry in the original construction \cite{Hida-92}
for the spin-$1/2$ model \eqref{eqn:original-Hida-ham} [see Fig.~\ref{fig:Hida}(a)].}
This interpretation will be particularly useful when we consider the cases with large positive $J_{\text{p}}$ (see the discussion in Sec.~\ref{sec:possible-SPTs}).

Actually, if we define a symmetry of the problem as an $\mathrm{SU}(4)$ operator $U$ acting on the Hilbert space, commuting
with the Hamiltonian \eqref{eqn:BLBQ-Hida-ham} and acting on observables ${\cal O}$ as ${\cal O} \rightarrow U {\cal O}  U^{\dagger}$, then $U$ and $e^{i k\pi/2} U$ ($k=1,2,3$) represent the same symmetry transformation.  One must therefore quotient out the $\mathbb{Z}_{4}$ generated by $(\pm I, \pm i I)$, i.e., the center
of SU(4) to define the global symmetry that acts faithfully, leading to $\mathrm{SU}(4)/\mathbb{Z}_{4}  \cong  \PSU(4) $ as the appropriate identification of the symmetry of model (\ref{eqn:BLBQ-Hida-ham}).
In what follows, we will mainly take this point of view, which is natural in the spirit of the Hida construction, to identify the SPT phases of the model \eqref{eqn:BLBQ-Hida-ham}.  Since $H^{2}(\PSU(4), \U(1)) = H^{2}(\PSO(6), \U(1)) \cong \mathbb{Z}_{4}$, four stable phases (one trivial and three topological) are possible in the presence of the on-site $\PSU(4)$ symmetry when $J_{p} \ne -1$.

\subsubsection{Inversion of $J_{\text{p}}$}
\label{sec:Jp-inversion}
On top of the  on-site continuous symmetry, the zero-temperature phase diagram has some additional symmetries which will be useful in mapping out the phase diagram.
When $J_{\text{p}} < 0$, the signs of the interactions [$J\,(=1)$ and $-J_{p}$] are the same and the model is invariant if we make a change of the coupling
$J_{\text{p}} \to J^{2}/J_{\text{p}}=1/J_{p}$ followed by overall multiplication of a positive factor $|J_{\text{p}}|/J = |J_{\text{p}}|$ and 1-site translation.   Therefore, the ground-state phase diagram must be symmetric with respect to:
\begin{equation}
J_{\text{p}} \to 1/J_{\text{p}}  \quad \text{(when $J_{p} <0$)} \; .
\label{eqn:symmetry-1}
\end{equation}

When $J_{\text{p}} > 0$, on the other hand, there is sign alternation in the couplings.  Therefore, a naive transformation $J_{\text{p}} \to 1/J_{\text{p}}$ turns, e.g., strongly ferromagnetic bonds into weakly ferromagnetic ones leaving all the others (with the strength $J$) intact
\[
\begin{split}
& \ldots, \, 1, \, - J_{\text{p}} , \, 1, \, - J_{\text{p}} , \, \ldots   \\
& \xrightarrow{J_{\text{p}} \to 1/J_{\text{p}}}
\ldots, \, 1, \, - 1/J_{\text{p}} , \, 1,  \, - 1/ J_{\text{p}} , \, \ldots
\end{split}
\]
and may essentially change the physics.  However, if we make a shift: $\theta \to \theta + \pi$ simultaneously, this changes
\[
\begin{split}
& \ldots, \, 1, \, - 1/ J_{\text{p}} , \, 1, \,  - 1/ J_{\text{p}} , \, \ldots  \\
& \xrightarrow{\theta \to \theta + \pi}
 \ldots, \, - 1,  \,  1/ J_{\text{p}} , \,  - 1,  1/ J_{\text{p}} , \,  \ldots
\end{split}
\]
and preserves the model up to the multiplicative factor $J_{\text{p}} \,(>0)$:
\begin{equation}
J_{\text{p}} \to 1/J_{\text{p}} \; , \quad    \theta \to \theta + \pi
\quad \text{(when $J_{p} > 0$)}  \; .
\label{eqn:symmetry-2}
\end{equation}

A remark is in order here about the interpretation of the phases.  For instance, in the original $S=1/2$ model \eqref{eqn:original-Hida-ham}, the phases for $-\infty < J_{p} <-1$ and $-1 < J_{p} < \infty$ are identified as trivial and topological [i.e., SPT Haldane phase; see Fig.~\ref{fig:Hida}(b)], respectively \cite{Hida-92}, whereas, according to the symmetry \eqref{eqn:symmetry-1}, they must be in the same phase.  The reason for this apparent discrepancy is that there are two different ways to interpret the ground states.  When considering the symmetries \eqref{eqn:symmetry-1} and \eqref{eqn:symmetry-2}, we regard the model \eqref{eqn:original-Hida-ham}
as an $S=1/2$ model.
On the other hand, in the Hida construction \cite{Hida-92} of SPT phases, we should consider a composite object made of a pair of $S=1/2$ spins on the $J_{p}$ bond [that takes an integer value $S=0$ or $1$; see Fig.~\ref{fig:Hida}(a)] as fundamental.  Therefore, the 1-site translation is {\em not} allowed in this viewpoint, and the symmetries \eqref{eqn:symmetry-1} and \eqref{eqn:symmetry-2}
which are accompanied by one-site translation may change the identification of phases in the composite-spin picture.
For instance, if singlets are formed on the $J_{p}$ bonds,
we identify the corresponding ground state as trivial since the composite spins are all quenched ($S=0$) on the individual (super)sites.  However, if the same situation occurs on the $J\,(=1)$ bonds, the ground state may be non-trivial.  A similar situation occurs in the BLBQ Hida model \eqref{eqn:BLBQ-Hida-ham}.

\subsection{Sketch of the Phase Structure}
\label{sec:known-phases}
\begin{figure}[htb]
\begin{center}
\includegraphics[width=\linewidth,clip]{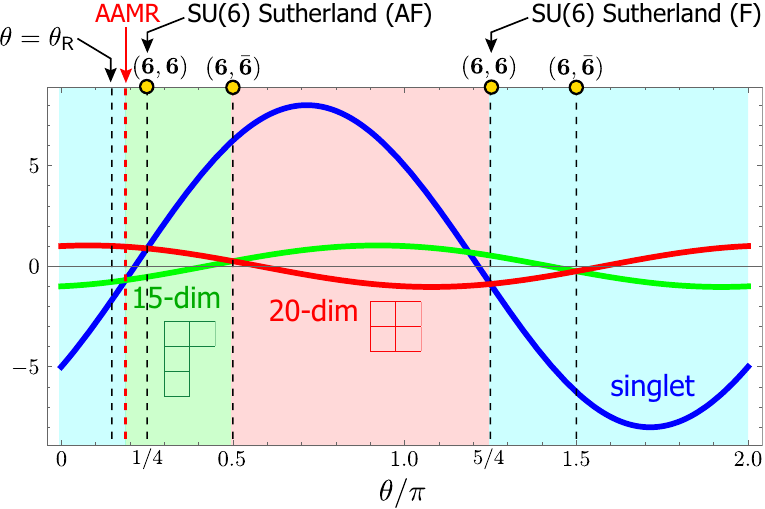}
\caption{(Color online) Energy levels of the two-site Hamiltonian \eqref{eqn:Hida-2site}.
Four yellow circles mark the points at which the symmetry is enlarged to $\SU(6)$;
at $\theta=\pi/4$ and $5\pi/4$, the Hamiltonian reduces to the permutation operator of two $\mathbf{6}$s [of $\SU(6)$] on adjacent sites reproducing the degeneracy pattern: $\mathbf{6}{\otimes}\mathbf{6}\cong \mathbf{15} {\oplus} \mathbf{21}$,
while, at $\theta=\pi/2$ and $3\pi/2$, it reduces to the singlet projector of $\SU(4)$ or $\SU(6)$ [see Eq. \eqref{eqn:SU4-biquadratic}].
See Secs.~\ref{sec:Reshetikhin-pt} and \ref{sec:AAMR-pt} for the meanings of the special points $\theta_{\text{R}}$ and ``AAMR'', respectively. }
\label{fig:SU4-BLBQ-2site}
\end{center}
\end{figure}

The analysis of the two-site Hamiltonian $h_{i}(\theta)$ [Eq.~\eqref{eqn:Hida-2site}] gives a good insight into the overall phase structure
of the model \eqref{eqn:BLBQ-Hida-ham}.
The two-site energy as a function of $\theta$ is shown in Fig.~\ref{fig:SU4-BLBQ-2site}.
Combining exact results obtained at particular points $(\theta,J_{p})$ and the symmetries found above, we can determine a rough structure of the phase diagram.

\subsubsection{Reshetikhin point}
\label{sec:Reshetikhin-pt}
Let us begin with a special point $\theta = \theta_{\text{R}} = \tan^{-1}(1/2) \approx 0.1476 \pi$ where the local Hamiltonian takes the following form:
\begin{equation}
\begin{split}
& h_{i}(\theta_{\text{R}}) = h^{\text{(R)}}_{i} \\
& = \cos \theta_{\text{R}}
\left\{
\sum_{A=1}^{15} S^{A}_{i} S^{A}_{i+1} + \frac{1}{8}\left(\sum_{A=1}^{15} S^{A}_{i} S^{A}_{i+1}\right)^{2}
\right\}
\; .
\end{split}
\label{eqn:S06-Reshetikhin}
\end{equation}
At $J_{p} = -1$, the $\mathrm{SO}(6)$-symmetric model \eqref{eqn:BLBQ-Hida-ham} becomes integrable as pointed out
by Reshetikhin [see Eq.~(5.1) of Ref.~\cite{Reshetikhin-85}].
According to the finite-size calculations based on the nested Bethe Ansatz \cite{de-Vega-87}, the ground state is gapless having the central charge $c=3$, which indicates the underlying $\text{SU(4)}_1 \,[\cong \Spin(6)_{1}]$ Wess-Zumino-Novikov-Witten (WZNW) conformal field theory (CFT).
We will use this fact to investigate the phase structure around $\theta=\theta_{\text{R}}$ and $J_{p}= -1$ in Sec.~\ref{sec:oddN1} by means of a field-theory analysis.

\subsubsection{Affleck-Arovas-Marston-Rabson (AAMR) State}
\label{sec:AAMR-pt}
\begin{figure}[htb]
\begin{center}
\includegraphics[width=\linewidth,clip]{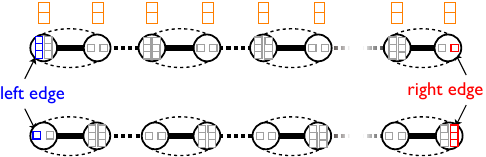}
\end{center}
\caption{Two degenerate AAMR ground states with broken charge conjugation $\mathcal{C}$.
A pair of auxiliary spins in $\mathbf{4}$ or $\bar{\mathbf{4}}$ at each site are projected onto $\mathbf{6}$.
Note that the edge states are different for these ground states.
\label{fig:AAMR-on-Hida}}
\end{figure}

From the plot of the two-site energy levels (Fig.~\ref{fig:SU4-BLBQ-2site}), we see that at
\begin{equation}
\theta = \theta_{\text{AAMR}} = \tan^{-1} (2/3) \approx 0.187\pi  \; ,
\label{eqn:AAMR-point}
\end{equation}
the $6^{2}=36$ levels of a two-spin cluster are grouped into $\mathbf{1}+\mathbf{15}$ and $\mathbf{20}$ (${\tiny \yng(2,2)}$) of $\SU(4)$.
Affleck et al. \cite{Affleck-A-M-R-91} realized that at $\theta=\theta_{\text{AAMR}}$, the local two-site Hamiltonian reduces to
the projector
\begin{equation}
h_{i}(\theta_{\text{AAMR}}) = \frac{6}{\sqrt{13}} P_{i,i+1}\left(\mathbf{20} \right) + \text{const,}
\label{eqn:AAMR-Hamiltonian}
\end{equation}
with the projector onto the subspace of the 20-dimensional representation (${\tiny \yng(2,2)}$) given by:
\begin{equation}
P_{i,i+1}\left(\mathbf{20} \right) = \frac{X^2}{12}+\frac{X}{2}+\frac{5}{12}  \quad
\left[ X := \sum_{A=1}^{15} S^{A}_{i}  S^{A}_{i+1}  \right]   \; ,
\end{equation}
which means that the ground state of the Hamiltonian \eqref{eqn:BLBQ-Hida-ham} with $- \infty < J_{p} <0$ (see the line indicated by ``AAMR line'' in
Fig.~\ref{fig:SU4-BLBQ-2site}) is frustration-free and given exactly
by valence-bond solid states shown in Fig.~\ref{fig:AAMR-on-Hida} (the AAMR states, hereafter) similar to the AKLT state for the Haldane phase \cite{Affleck-K-L-T-88}.
As in the AKLT state, the AAMR states are constructed by first decomposing the physical spin
${\tiny \yng(1,1)}$ on each site in two different ways
\begin{equation}
\text{(i)} \; {\tiny \yng(1,1)} \to {\tiny \yng(1)}\otimes {\tiny \yng(1)}
\quad  \text{or} \quad
\text{(ii)}\; {\tiny \yng(1,1)} \to {\tiny \yng(1,1,1)}\otimes {\tiny \yng(1,1,1)} \; ,
\end{equation}
and then by forming singlets between the ${\tiny \yng(1)}$ and ${\tiny \yng(1,1,1)}$ irreps on neighboring sites (see Fig.~\ref{fig:AAMR-on-Hida}).
The two possible ways of arranging (i) and (ii) lead to the two degenerate frustration-free ground states of the Hamiltonian
\eqref{eqn:AAMR-Hamiltonian}  that spontaneously break charge-conjugation $\mathcal{C}$ symmetry.\footnote{%
When $J_{p}= -1$, one-site translation is also broken.}

Identifying the topological property of the two states in Fig.~\ref{fig:AAMR-on-Hida} needs some care since there are two viewpoints as we have discussed in Sec.~\ref{sec:on-site-sym}.   Let us first consider the case $J_{p}= - 1$ where the system is invariant under 1-site translation.
At first sight, one might conclude that these two states correspond to distinct SPT phases, since they feature different pairs of the left and right edge states,
i.e., the spinor (${\tiny \yng(1)}$) on one edge and antispinor (${\tiny \yng(1,1,1)}$) on the other (see Fig.~\ref{fig:AAMR-on-Hida}), both of which are projective representations of SO(6). In this respect, the two states were interpreted as an $\text{SPT}^{2}$ phase in Ref.~\onlinecite{Cai-J-Z-25}.

However, if we take $\SO(6)$ as the on-site symmetry (as is natural when the system is translation invariant), these ground states should be thought of as belonging to the same SPT phase protected by $\SO(6)$.  Indeed, since $H^{2}(\mathrm{SO}(6), \mathrm{U}(1)) \cong \mathbb{Z}_{2}$, the two seemingly different edge states (i.e., spinor and antispinor) belong to the {\it same} non-trivial cohomology class and should be treated as topologically identical.
Although this may seem counterintuitive, this is the case since the two edge states are convertible into each other by fusing them with the bulk spins (in ${\tiny \yng(1,1)}$).  The two ground states are therefore distinguished not by their topological class but by the spontaneously broken charge-conjugation $\mathcal{C}$ which is detected by the local order parameter \eqref{Cbreaking}. The two-fold ground-state degeneracy at $\theta=\theta_{\text{AAMR}}$ also is consistent with the Lieb-Schultz-Mattis (LSM) theorem,  which rules out a unique translation-invariant gapped ground state in 1D SO(6) spin chain with the vector representation on each site \cite{Tu-O-11,Jian-B-X-18}.

On the other hand, when $J_p \neq -1$, neighboring sites can be grouped into composite-spins, so that the correct on-site symmetry is $\PSU(4) \simeq \PSO(6)$ as discussed above. Since the bulk composite-spin can take three possible representations: $\bullet$, ${\tiny \yng(2,1,1)}$, and ${\tiny \yng(2,2)}$ (see Eq. (\ref{decomp})), the two edge states ${\tiny \yng(1)}$ and ${\tiny \yng(1,1,1)}$ can no longer be converted into each other by fusing the bulk spins. Therefore the two edge states ${\tiny \yng(1)}$ and ${\tiny \yng(1,1,1)}$ are clearly distinguished. As a consequence, the two states in Fig.~\ref{fig:AAMR-on-Hida} are topologically distinct and can be identified with the two {\em chiral}  ($n_{\text{top}} = 1,3$) $\PSU(4)$ SPT phases, that spontaneously break inversion symmetry as well \cite{Rachel-S-S-T-G-10,Morimoto-U-M-F-14,Roy-Q-18,Ueda-M-M-18,Fromholz-C-L-P-T-19,Capponi-F-L-T-20}.

\subsubsection{Four SU(6)-symmetric lines}
\label{sec:SU6-points}
As can be seen in Fig.~\ref{fig:SU4-BLBQ-2site}, at the four values $\theta=\pi/4,5\pi/4$ and $\pi/2,3\pi/2$,
the spectrum of $h_{i}(\theta)$ exhibits additional degeneracy suggesting the existence of an enlarged SU($6$) symmetry.

At $\theta=\pi/4$ and $5\pi/4$, the levels for the singlet and $\mathbf{20}$ cross and the $36$ levels split into a group of 15 states and that of $(1+20)$ states [see the yellow circles in Fig.~\ref{fig:SU4-BLBQ-2site} indicated as ``$\SU(6)$ Sutherland (AF/F)''], which fits the following decomposition of the $\SU(6)$ representations:
\begin{equation}
\begin{split}
{\tiny \yng(1)} \, \otimes \, {\tiny \yng(1)} \;\;  & \sim \;\; {\tiny \yng(1,1)} \;\; \oplus \;\;  {\tiny \yng(2)}  \; .  \\
\mathbf{6}  \; \times \; \mathbf{6} \; \; & = \;\; \mathbf{15} \, \text{(anti-sym)}\; + \;  \mathbf{21} \, \text{(sym)}
\end{split}
\label{eqn:CG-decomp-SU6-6by6}
\end{equation}
This clearly suggests that at $\theta=\pi/4$ and $5\pi/4$, the system can be viewed as an SU(6) spin chain with the defining representation ($\mathbf{6}$) on each site:
\begin{equation}
\begin{split}
& h_{i} \left(\theta = \tfrac{\pi}{4}, \tfrac{5\pi}{4} \right) = \pm h^{(\mathbf{6},\mathbf{6})}_{i}  \\
& = \pm \frac{1}{\sqrt{2}}
\left\{
\sum_{A=1}^{15} S^{A}_{i} S^{A}_{i+1} + \frac{1}{4}\left(\sum_{A=1}^{15} S^{A}_{i} S^{A}_{i+1}\right)^{2}
\right\}   \\
& = \pm \frac{1}{\sqrt{2}} \left\{
\frac{1}{4} +  \mathcal{P}_{\text{SU(6)}} (i,i+1)
\right\},
\quad [ \text{$+(-)$ for $\theta = \tfrac{\pi}{4} (\tfrac{5\pi}{4})$} ]
\end{split}
\label{eqn:SU6-Sutherland}
\end{equation}
where $\mathcal{P}_{\text{SU(6)}} (i,i+1)$ is the $\SU(6)$ permutation operator that interchanges the states at the sites $i$ and $i+1$.

When $J_{p}= -1$ (i.e., when the chain is translationally invariant), the Hamiltonian \eqref{eqn:BLBQ-Hida-ham} at $\theta=\pi/4, 5\pi/4$ allows the exact Bethe-ansatz solution \cite{Sutherland-75},
and it is known that at $\theta=\pi/4$ the system is described at low energies by the level-1 $\SU(6)$ WZNW model \cite{Affleck-88} [see the point in Fig.~\ref{fig:SU4-BLBQ-2site}
marked as ``Sutherland $\SU(6)$ (AF)''].

\begin{figure*}[t]
\begin{center}
\includegraphics[width=\linewidth,clip]{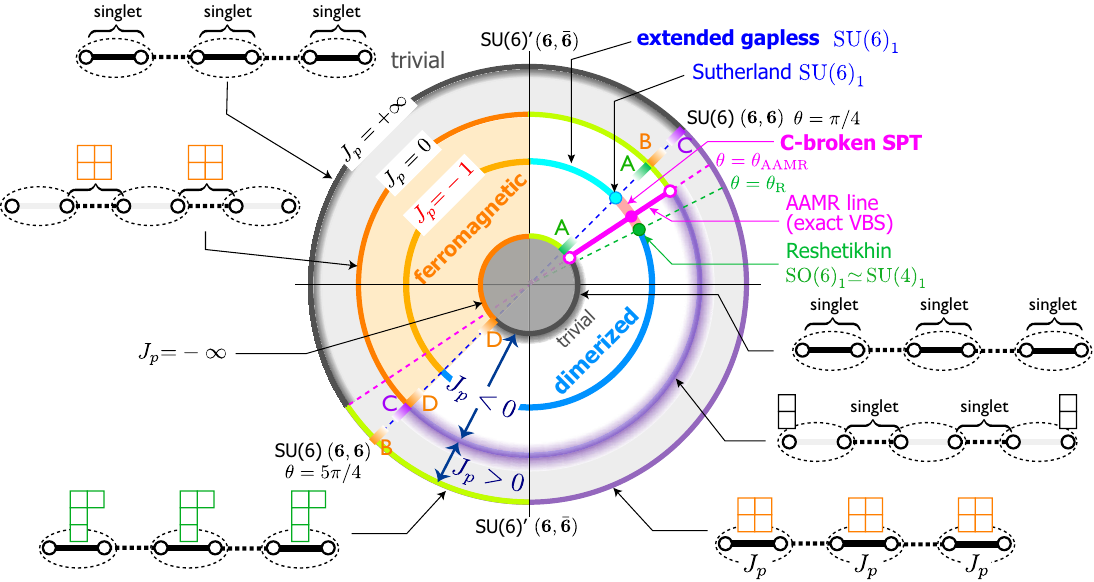}
\end{center}
\caption{Preliminary phase diagram of the $\SO(6)$ BLBQ Hida model \eqref{eqn:BLBQ-Hida-ham} ($J$ is set to $J=1$).
The phase structure inside the circle $J_{\text{p}}= 0$ (decoupling point), i.e., $-\infty < J_{\text{p}}< 0$ exhibits
the symmetry $J_{p} \leftrightarrow 1/J_{p}$ \eqref{eqn:symmetry-1}.  On the other hand, outside the circle $J_{\text{p}}=0$  ($0 < J_{\text{p}} < + \infty$)
the phase diagram exhibits the second symmetry \eqref{eqn:symmetry-2}.
On the uniform line ($J_{\text{p}}=-1$), four phases exist \cite{Affleck-A-M-R-91}: (i) spontaneously dimerized phase which is expected to be adiabatically connected to the trivial SU(4)-singlet phases (at $J_{\text{p}}=0$ and $- \infty$), (ii) $\mathcal{C}$-breaking SPT phase [protected by $\SO(6)$], (iii) extended $\SU(6)_{1}$ criticality, and (iv) ferromagnetic phase.   On the four lines shown as ``$\SU(6)$'' and ``$\SU(6)^{\prime}$'', the system acquires extended $\SU(6)$ symmetry.
In the regions A and B (C and D), the effective $\SU(6)$ Hamiltonian \eqref{eqn:SU6-large-Jp-Heisenberg} in $\mathbf{15}$ ($\mathbf{21}$) describes the system; in the regions A and C, multiple ground states are predicted, while ferromagnetic ground states are expected in B and D [points with the same label are related to each other by the symmetries \eqref{eqn:symmetry-1} and \eqref{eqn:symmetry-2}].
All along the ``AAMR line'' (except at $J_{p}= -\infty$ and $0$), the ground state is exactly given
by the valence-bond-solid states in Ref.~\cite{Affleck-A-M-R-91}.
\label{fig:PhaseDiag-BLBQ}}
\end{figure*}

\begin{table}[t]
\caption{\label{tab:SU6-large-Jp-Heisenberg} The large-$|J_{p}|$ effective Hamiltonian \eqref{eqn:SU6-large-Jp-Heisenberg} on the $\SU(6)$-symmetric lines. The labels A, B, C, and D refer to the four regions on the $\SU(6)$ lines in Fig.~\ref{fig:PhaseDiag-BLBQ}.
}
\begin{ruledtabular}
\begin{tabular}{lcc}
 &  $\theta=\tfrac{\pi}{4}$  &  $\theta=\tfrac{5\pi}{4}$  \\
\hline
$J_{p}<0$ &  $\mathbf{15}$, $+$ (antiferro), A  &  $\mathbf{21}$, $-$ (ferro), D  \\
\hline
$J_{p}>0$ &  $\mathbf{21}$, $+$ (antiferro), C  &  $\mathbf{15}$, $-$ (ferro), B
\end{tabular}
\end{ruledtabular}
\end{table}
When $| J_{p} | \gg 1$, depending on the sign of $J_{p}$ and the value of $\theta\,(=\pi/4 , 5\pi/4)$ (the four corresponding regions are shown as A, B, C, and D in Fig.~\ref{fig:PhaseDiag-BLBQ}), the antisymmetric representation $\mathbf{15}$ (${\tiny \yng(1,1)}$) or the symmetric one $\mathbf{21}$ (${\tiny \yng(2)}$) is formed on each $J_{p}$ bond, and
the effects of weak $J$ coupling may be taken into account by the first-order effective Hamiltonian:
\begin{equation}
\mathcal{H}_{\text{large-}J_{p}}
= \pm \frac{J}{4\sqrt{2}} \sum_{i} \sum_{A=1}^{35} \mathcal{S}^{A}_{i} \mathcal{S}^{A}_{i+1}   ,
\quad [ \text{$+(-)$ for $\theta = \tfrac{\pi}{4} (\tfrac{5\pi}{4})$} ]
\label{eqn:SU6-large-Jp-Heisenberg}
\end{equation}
with $\mathcal{S}^{A}_{i}$ standing for the $\SU(6)$ generators in the 15 (${\tiny \yng(1,1)}$) or 21(${\tiny \yng(2)}$)-dimensional representation
(see Table~\ref{tab:SU6-large-Jp-Heisenberg} for which model is chosen for the four different cases A, B, C, and D).

These models are no longer integrable, whereas it is predicted \cite{Affleck-88,Dufour-N-M-15,Yao-H-O-19,Wamer-L-M-A-20,Wamer-A-20bis} that the ground states for antiferromagnetic spin-exchange are three-fold degenerate breaking the translation symmetry.  When the sign is ferromagnetic, we expect that the ground states are given by
the following fully-symmetric ferromagnetic states
\begin{equation}
\underbrace{{\tiny \yng(10)} }_{2N_{p}}  \quad \text{for $\mathbf{21}$} \; , \quad
\underbrace{ {\tiny \yng(5,5)} }_{N_{p}}  \quad \text{for $\mathbf{15}$}
\label{eqn:ferromagnetic-GS}
\end{equation}
($N_{p}$ denotes the number of the $J_{p}$ bonds).
By the symmetries \eqref{eqn:symmetry-1} and \eqref{eqn:symmetry-2}, we expect essentially the same ground states around $J_{p}=0$
(see the four points A, B, C, and D near the $J_{p}=0$ circle in Fig.~\ref{fig:PhaseDiag-BLBQ}).

On the other hand, when $\theta=\pi/2$ and $3\pi/2$ [the two yellow points in Fig.~\ref{fig:SU4-BLBQ-2site} marked as ``$(\mathbf{6},\bar{\mathbf{6}})$''],
the degeneracy pattern ($1+35$) suggests another $\SU(6)$ decomposition
\footnote{%
Under $\SU(4)$, the $\mathbf{35}$ of $\SU(6)$ further splits into $\mathbf{15}\oplus\mathbf{20}$,
while the $\SU(6)$ singlet $\bullet$ remains to be the singlet in $\SU(4)$ as well.}

\begin{equation}
\begin{split}
 {\tiny \yng(1)} \; \otimes \;  {\tiny \yng(1,1,1,1,1) } \;\;  & \sim \;\; \bullet \;\; \oplus \;\;   {\tiny \yng(2,1,1,1,1) } \; . \\
 \mathbf{6}  \;\; \times \;\; \bar{\mathbf{6}} \; \; & = \;\; \mathbf{1} \, \text{(singlet)} \;\; + \;\;  \mathbf{35} \, \text{(adjoint)}
\end{split}
\label{eqn:CG-decomp-SU6-6by6bar}
\end{equation}
In fact, if we identify the six-dimensional ${\tiny \yng(1,1)}$ spins on odd (even) sites with $\mathbf{6}$ ($\bar{\mathbf{6}}$) of $\SU(6)$, we can express the local Hamiltonian at $\theta=\pi/2, 3\pi/2$ by the singlet projector of $\SU(6)$:
\begin{equation}
\begin{split}
& h_{i}\left( \theta= \tfrac{\pi}{2}, \tfrac{3\pi}{2} \right) =  \pm h^{(\mathbf{6},\bar{\mathbf{6}})}_{i}  \\
&= \pm \frac{1}{4}
\left(\sum_{A=1}^{15} S^{A}_{i} S^{A}_{i+1} \right)^{2}
= \pm   \left\{
\frac{1}{4} +  6 P^{(\mathbf{6},\bar{\mathbf{6}})}_{\text{singlet}} (i,i+1)
\right\}
\end{split}
\label{eqn:SU4-biquadratic}
\end{equation}
[$+$ ($-$) is for $\theta=\pi/2$ ($\theta=3\pi/2$)].
We may expect that this singlet ground state persists at least for small $| J_{p} |$ or for large enough $-J_{p} (\gg J >0)$.
It is exactly known \cite{Barber-B-89,Affleck-SUN-90} that the ground state develops spontaneous dimerization even along the uniform line $J_{p}= -1$.

\subsubsection{Ferromagnetic phase}
The plot of the two-site energy in Fig.~\ref{fig:SU4-BLBQ-2site} shows that when $J_{p}=0$ the states with maximal ``spin'' (i.e., 20-dimensional representation ${\tiny \yng(2,2)}$; see the red line) becomes the ground state for a large window $\pi/2 < \theta < 5\pi/4$, which suggest the tendency toward ferromagnetism.
In fact, it is easy to see that the ferromagnetic states which are the completely symmetric combinations of all the local spins give the exact frustration-free ground state for $\pi/2 < \theta < 5\pi/4$ as far as $-\infty < J_{p} <0$ (see the orange region in Fig.~\ref{fig:PhaseDiag-BLBQ}).

When $J_{p} >0$, on the other hand, the interactions on $J$ and $J_{p}$ bonds have opposite signs and
the ferromagnetic eigenstates no longer optimize both simultaneously (i.e., they are not frustration-free any more).
Sufficiently small $J_{p} \,(>0)$ may be treated by degenerate perturbation within a degenerate subspace formed by the 20-dimensional spins (${\tiny \yng(2,2)}$) on the $J$ bonds. The resulting effective Hamiltonian is an $\SU(4)$ spin model of the 20-dimensional spins, which can host non-trivial phases such as a $\PSU(4)$ SPT phase \cite{Nonne-M-C-L-T-13}.

\subsubsection{Dimerized phase}
When $J_{p}=0$, the ground state is given by a product of local $\SU(4)$ singlets on the $J$ bonds for $-3\pi/4 < \theta < \theta_{\text{AAMR}}$.
As the singlet state is non-degenerate, we may expect that it persists at least for $| J_{p} | \ll J$ (see Fig.~\ref{fig:PhaseDiag-BLBQ}).  Due to the symmetry \eqref{eqn:symmetry-2}, we expect that a similar dimer-singlet state is the ground state also for $J_{p} \gg J \,(>0)$ and
$\pi/4 < \theta < \theta_{\text{AAMR}}+\pi$.  Note that this $\SU(4)$ singlet phase contains the $\SU(6)$ singlet phase on the line $\theta=3\pi/2$ mentioned in Sec.~\ref{sec:SU6-points}.

\subsubsection{Symmetry protected topological phases}
\label{sec:possible-SPTs}
\begin{figure}[H]
\begin{center}
\includegraphics[width=\linewidth,clip]{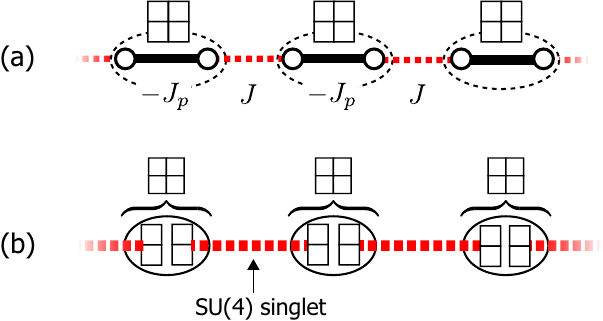}
\end{center}
\caption{(a) When $-\pi/2 < \theta < \pi/4$, $J_{p} \gg J \, (=1)$, $\SU(4)$ spins in $\mathbf{20}$ are formed on the $J_{\text{p}}$ bonds.
(b) The topological (SPT) ground state of the effective Hamiltonian \eqref{eqn:SU4-20-Heisenberg}.
\label{fig:SU4-VBS-20rep-by-Hida}}
\end{figure}

On top of the AAMR SPT phase ($\theta=\theta_{\text{AAMR}}$, $-\infty < J_{p} <0$) mentioned above, there are a few more regions in which SPT phases are expected.
The first possibility is $-\pi/2 < \theta < \pi/4$, $J_{p} \gg J \, (=1)$ where the 20-dimensional representation ($\mathbf{20}$; ${\tiny \yng(2,2)}$) is formed
on each $J_{p}$ bond [see Fig.~\ref{fig:SU4-VBS-20rep-by-Hida}(a)].
The effects of the weak $J\, (=1)$ interactions can be taken into account by degenerate perturbation within a manifold spanned by the preformed 20-dimensional spins on the individual $J_{p}$ bonds.   The resulting effective Hamiltonian is complicated for generic $\theta$, whereas at $\theta=0$ (the Heisenberg point)
we can easily find the following effective Hamiltonian:
\begin{equation}
\mathcal{H}_{\mathbf{20}} = \frac{J}{4} \sum_{i} \sum_{A=1}^{15} S^{A}_{i}(\mathbf{20}) S^{A}_{i+1}(\mathbf{20})   ,
\label{eqn:SU4-20-Heisenberg}
\end{equation}
with $S^{A}_{i}(\mathbf{20})$ being the $\SU(4)$ generators in the 20-dimensional representation (${\tiny \yng(2,2)}$).
The spin model \eqref{eqn:SU4-20-Heisenberg} has been investigated
numerically in Refs. \onlinecite{Nonne-M-C-L-T-13,Bois-C-L-M-T-15}, and the ground state has been shown to be an $n_{\text{top}}= 2$ SPT phase protected by the  $\PSU(4)$ symmetry (see Fig.~\ref{fig:SU4-VBS-20rep-by-Hida}(b)).

The second promising region is $\theta_{\text{AAMR}} - \pi < \theta < - \pi/2$, $J_{p} \gg J \, (=1)$ where a pair of spins on each $J_{p}$ bond form 15-dimensional
(adjoint) representation (${\tiny \yng(2,1,1)}$) (see the green region on the outer most circle in Fig.~\ref{fig:PhaseDiag-BLBQ}).  However, even at the $\mathrm{SU}(6)$ point $\theta= - 3\pi/4$, the effective Hamiltonian is not a simple Heisenberg model and we need numerics to identify the nature of the ground state (see Sec.~\ref{sec:dmrg}).
We numerically obtained the two-site effective Hamiltonian within the above subspace.
To first order in $J/J_p$, the lowest state of two neighboring adjoints is the $\mathbf{84}$ $\left( {\tiny \yng(4,2,2)}\right)$ for $\theta<5\pi/4$ (the ferromagnetic combination of two adjoints)
and the singlet for $\theta>5\pi/4$.  This suggests that another ferromagnetic phase, which is a fully symmetric combination of spins in the adjoint representation,
appears between $\theta=\pi + \theta_{\text{AAMR}}$ and $5\pi/4$ for small $J/J_{p}$.

\subsubsection{Uniform chain line $J_{p}= -1$}\label{sec:uniform}
The uniform chain limit $J_{p}= -1$ has been studied in Refs.~\onlinecite{Affleck-A-M-R-91,Paramekanti2007,Tu-Z-X-08}.
For completeness, let us summarize their main findings.
\begin{itemize}
\item $\pi/2 < \theta < 5\pi/4$:
First, there is a large ferromagnetic phase when $\pi/2 < \theta < 5\pi/4$, which we have found in the above to persist for $-\infty < J_{p} < 0$.
Note that the two $\SU(6)$ points ($\theta=\pi/2$ at which $\mathbf{6}$ and $\bar{\mathbf{6}}$ appear in an alternating manner and $5\pi/4$ where the 
$\mathbf{6}$ is assigned everywhere) mark the termination points of the ferromagnetic phase (see Fig.~\ref{fig:PhaseDiag-BLBQ}).
\item $-3\pi/4 < \theta < \theta_{\text{R}}$: Next to the ferromagnetic phase lies a large (spontaneously) dimerized phase up to
the solvable Reshetikhin point ($\theta=\theta_{\text{R}}$) \cite{Reshetikhin-85}.
\item $\theta_{\text{R}} < \theta < \pi/4$: The dimerized phase is taken over by a gapped valence-bond phase with broken charge conjugation
($\mathcal{C}$) symmetry.
The $\mathcal{C}$-breaking phase can be understood easily for $\theta=\theta_{\text{AAMR}}$
($\tan \theta_{\text{AAMR}} = 2/3$) where exact two-fold degenerate ground states can be found with massive excitations,
uniform bond amplitudes, and nonzero values of the following three-site order parameter:
\begin{equation}
\begin{split}
& O_{\mathcal{C}} = \mathrm{Tr} (S_{i} S_{i+1} S_{i+2}) + (i \leftrightarrow i+2) \\
& = [S_{i}]_{\alpha\beta}  [S_{i+1}]_{\beta\gamma}  [S_{i+2}]_{\gamma\alpha} + (i \leftrightarrow i+2) \\
&= 6 P_{\mathbf{10}}(i,i+1,i+2) - 6 P_{\overline{\mathbf{10}}}(i,i+1,i+2),
\end{split}
\label{Cbreaking}
\end{equation}
with $P_{\mathbf{10}}(i,i+1,i+2)$ and $P_{\overline{\mathbf{10}}}(i,i+1,i+2)$ projecting states of the three spins $(i,i+1,i+2)$ onto
the representations $\mathbf{10}$ and $\overline{\mathbf{10}}$, respectively.
With our normalization, the order parameter takes $\pm 5/3 (-1)^{i}$ in each ground state.
The phase ends at an $\SU(6)_{1}$ critical point.

\item $\pi/4 < \theta<\pi/2$:
A $6$-fold degenerate gapped phase has been predicted in Ref.~\cite{Affleck-A-M-R-91}, whereas we will argue
in Secs.~\ref{sec:weakcoupling} and \ref{sec:dmrg} that there is an extended gapless phase [of the $\SU(6)_{1}$ universality] at least near the critical point $\theta=\pi/4$.
\end{itemize}

\subsubsection{Global phase diagram}
\label{sec:sketchphasediag}
Based on the analysis presented in this subsection,  we  propose a global phase diagram of the $\SU(4)$ BLBQ Hida model \eqref{eqn:BLBQ-Hida-ham} which is described in Fig.~\ref{fig:PhaseDiag-BLBQ}. In the next sections, we test this prediction using a field-theory approach near two integrable gapless points and iDMRG numerical calculations.
\section{Low-energy approach near two integrable points}
\label{sec:weakcoupling}

In this section, we investigate the phase structure around two special points in the phase diagram which correspond to two different critical integrable spin models along the uniform line $J_{p}= -1$, i.e., (i) the Reshetikhin point ($\tan \theta_{\mathrm{R}} = 1/2$) and (ii) the $\SU(6)$ Sutherland one at $\theta= \pi/4$.
To this end, we derive two different low-energy effective field theories for the model \eqref{eqn:BLBQ-Hida-ham} around the above special points.  The key results of this section are summarized in Fig.~\ref{fig:PhaseDiag-EFT}.

\subsection{Low-energy approach near the Reshetikhin  point (\boldmath{$\theta= \theta_{\text{R}} = \tan^{-1} (1/2)$})}
\label{sec:oddN1}

\subsubsection{Continuum limit description}
\label{sec:contlimitmodel2}
As discussed in Sec.~\ref{sec:known-phases}, the lattice Hamiltonian \eqref{eqn:BLBQ-Hida-ham} is integrable at $J_p = - 1$ and $\theta_{\text{R}} = \tan^{-1}(1/2) \approx 0.1476 \pi$ (the point marked by ``Reshetikhin'' in Fig.~\ref{fig:PhaseDiag-BLBQ}) \cite{Reshetikhin-85}.  At this Reshetikhin point,
the model exhibits a quantum critical behavior in the $\SU(4)_1$ universality class with central charge $c=3$ \cite{de-Vega-87,Affleck-A-M-R-91}. This quantum critical point provides a starting point for a low-energy analysis of the phases in its  vicinity, for  $\theta \simeq \theta_{\text{R}}$ and $J_p \simeq - 1$.

Following Ref.~\onlinecite{Affleck-A-M-R-91}, the spin operators of the lattice model \eqref{eqn:BLBQ-Hida-ham} can be expressed in terms of the $\SU(4)_1$ chiral currents $J^{A}_{\text{R,L}}$ and the SU(4) WZNW $g$ matrix field with scaling dimension $3/4$:
\begin{equation}
S^{A}_{n}/a_0 \simeq J^{A}_{\text{L}} (x) +  J^{A}_{\text{R}} (x) + \left(-1\right)^{n} \left\{ i  \lambda   \;  \mathrm{Tr} [ g(x)  T^A ]  + {\rm H.c.}\right\}   \; ,
\label{spinop}
\end{equation}
where $x = n a_0$, $a_0$ is the lattice spacing,  and $ \lambda$ is a non-universal constant which will be chosen positive in the following  for a matter of convenience. In Eq. (\ref{spinop}), $T^A$ are the generators in the fundamental representation ${\bf 4}$ (${\tiny \yng(1)}$)  of the SU(4) group. The one-step translation symmetry $\mathcal{T}_{a_0}$ ($S^{A}_{n}  \rightarrow  S^{A}_{n+1}$) along the uniform chain line ($J_p = - 1$) is represented as follows within the continuous description  \eqref{spinop}: $g \rightarrow - g$.

The $\SU(4)_1$ critical point  is described by the  WZNW model with Euclidean action \cite{Witten-WZ-83,Knizhnik-Z-84}:
\begin{equation}
\begin{split}
 {\cal S}_{\rm WZNW} =&  \frac{1}{8\pi} \int_{M_2} d^2 x \; {\rm Tr} \; (\partial_{\mu} g^{\dagger} \partial_{\mu} g)  \\
& + \frac{i }{12\pi}   \int_{M_3} d^3 y \; \epsilon^{\alpha \beta \gamma}
 {\rm Tr} \; (g^{\dagger} \partial_{\alpha} g g^{\dagger} \partial_{\beta} g g^{\dagger} \partial_{\gamma} g) \; ,
 \end{split}
\label{WZW}
\end{equation}
$M_3$ being a 3-dimensional manifold whose boundary is the 2-dimension Euclidean space: $\partial M_3 = M_2$. The action (\ref{WZW}) has several important global symmetries.  The correct continuous global symmetry of \eqref{WZW} is
$[\SU(4)_{\text{L}} \times \SU(4)_{\text{R}}] / \mathbb{Z}^{\text{(v)}}_{4}$, in which $\SU(4)_{\text{L}} \times \SU(4)_{\text{R}}$ acts as
$g \rightarrow V_{\text{L}} \, g \,V_{\text{R}}^{\dagger}$ [$V_{\text{L,R}} \in \SU(4)$].
Since the center $\mathbb{Z}^{\text{(v)}}_{4}$ of SU(4) acting as: $V_{\text{L,R}}  \rightarrow \be^{i 2\pi/4}  V_{\text{L,R}}$ has no effect on $g$,
the $\mathbb{Z}^{\text{(v)}}_4$ quotient is necessary.
 On top of this global symmetry, the action \eqref{WZW} is also invariant under the one-step translation symmetry $\mathcal{T}_{a_0}$: $g \rightarrow - g$ as well as under the ${\mathbb{Z}}_2$ charge conjugation symmetry $\mathcal{C}$: $g \rightarrow g^{*}$.

With all these definitions, we can now perform a continuum limit of the model \eqref{eqn:BLBQ-Hida-ham} in the vicinity of the $\SU(4)_1$ quantum critical point (the point ``Reshetikhin'' in Fig.~\ref{fig:PhaseDiag-BLBQ}). To this end, we introduce the parametrization: $ \theta \rightarrow  \theta_{\text{R}}  + \epsilon$ and $J_p = - 1 - \eta$ with $|\epsilon |  \ll 1$ and $|\eta |  \ll 1$. Using the description (\ref{spinop}), the low-energy effective action takes the form:
\begin{equation}
\begin{split}
{\cal S} = &  {\cal S}_{\text{WZNW}} +  \delta \int d^2 x   \left[ ({\rm Tr} \, g)^2 -  {\rm Tr} (g^2) \right]    \\
& -  \gamma   \int d^2 x  \left[  {\rm Tr} \, g  + {\rm Tr} \, g^{\dagger} \right] + \lambda_{\rm cc} \int d^2 x  \; \sum_{A=1}^{15} J^{A}_{\text{L}} J^{A}_{\text{R}}  \; ,
\end{split}
\label{WZWintfull}
\end{equation}
with $\delta = c \epsilon$, $\gamma = b  \eta$ and $b,c$ are positive constants. When $\gamma =0$, the action has been obtained in Ref.~\onlinecite{Affleck-A-M-R-91}. The perturbation (the $\delta$-term) in Eq.~\eqref{WZWintfull} corresponds to the $\SU(4)_1$ primary field  with scaling dimension $1$ which transforms in the self-conjugate ${\tiny \yng(1,1)}$ representation of $\SU(4)$. It is the only strongly relevant operator which is invariant under the one-step translation symmetry $\mathcal{T}_{a_0}$ ($g \rightarrow - g$). Neglecting the current-current perturbation, the action (\ref{WZWintfull})  with $\gamma =0$ is a massive integrable field theory as it will be seen in the next subsection.

The nature of the gapful phases along the uniform line $J_p = - 1$ can be determined by minimizing the interaction in Eq.~\eqref{WZWintfull} for $\gamma =0$.  When $\delta <0$ (respectively $\delta > 0$)  it leads to $g = \pm I$ (respectively  $ g = \pm i I$), $I$ being the $4 \times 4$ identity matrix. In this respect, the four elements of the center group $\mathbb{Z}^{\text{(v)}}_{4}$ of SU(4) are thus selected and each phase is two-fold degenerate.
It is convenient to characterize the resulting phases using the following set of local order parameters.
The first detects dimerization of the bond strength:
\begin{equation}
 {\cal O}_{\text{D}} =  (-1)^{n} \sum_{A=1}^{15} S^A_{n} S^A_{n+1}  \sim  {\rm Tr} \, g  + {\rm Tr} \,  g^{\dagger} \; ,
\label{Sdimer}
\end{equation}
while the second is the three-spin operator \eqref{Cbreaking} detecting breaking of $\mathcal{C}$ ($g \rightarrow g^{*}$),
whose staggered component is given by \cite{Affleck-A-M-R-91}:
\begin{eqnarray}
 {\cal O}_{\mathcal{C}}   \sim  - i \left(  {\rm Tr} \, g  - {\rm Tr} \, g^{\dagger} \right) \; .
\label{Corder}
\end{eqnarray}

In the $\delta <0$ (i.e., $\theta < \theta_{\text{R}}$) phase with $g = \pm I$, the one-step translation symmetry $g\rightarrow -g$ is broken, whereas $\mathcal{C}$ is not, which implies
$\langle  {\cal O}_{\text{D}} \rangle \neq 0$ and $\langle  {\cal O}_{\mathcal{C}} \rangle = 0$.
It corresponds to the singlet phase labeled by ``dimerized'' in Fig.~\ref{fig:PhaseDiag-BLBQ}, in which two different singlet patterns shown there constitute the degenerate ground states.

In contrast,  when $\delta > 0$ ($\theta > \theta_{\text{R}}$), the dimerization operator does not condense:  $\langle  {\cal O}_{\text{D}} \rangle = 0$ since $g = \pm i I$, whereas the one-step translation is still broken.  Now $\langle  {\cal O}_{\mathcal{C}} \rangle \ne 0$ instead and the charge conjugation $g\rightarrow g^{*}$ is spontaneously broken (hence the product $\mathcal{C} \mathcal{T}_{a_0}$ is preserved).
This may be identified with the $\mathcal{C}$-breaking phase discussed in Sec.~\ref{sec:known-phases}.
The effective field theory at $\gamma =0$ thus describes the competition between the dimerized ($\theta < \theta_{\text{R}}$) and
$\mathcal{C}$-breaking ($\theta > \theta_{\text{R}}$) phases with the emergence of a $\SU(4)_1$ quantum critical behavior that stems from this competition.

When $\gamma \ne 0$ ($J_{p} \neq -1$), the one-step translation symmetry $\mathcal{T}_{a_0}$ is now explicitly broken, and strongly relevant operators ${\rm Tr} \,g$ and   ${\rm Tr} \, g^{\dagger}$ with scaling dimension $3/4$ are no longer forbidden by lattice symmetries and indeed appear in the action \eqref{WZWintfull}. These operators are more relevant than the $\delta$-term with scaling dimension one which is responsible for the formation of the dimerized and $\mathcal{C}$-breaking phases above.

Precisely at $\theta= \theta_{\text{R}}$ (i.e., $\delta=0$), a spectral gap opens when  $\gamma \ne 0$.
 When $\gamma >0$ (respectively $\gamma <0$), a unique solution $g= I$ (respectively $g= - I$) is selected, and a fully gapped non-degenerate singlet phase is stabilized on either side of the  $J_p = - 1$ line (see Fig.~\ref{fig:PhaseDiag-BLBQ}). These two phases are exchanged by the one-step translation symmetry $g \to -g$. The phase with $J_p <  -1$ ($\gamma>0$) is trivial since spins are quenched on each $J_{p}$ bond (no edge state appears even when we cut the chain at a $J$ bond). In contrast, the  singlet phase with $J_p >  -1$ ($\gamma<0$) hosts an edge state in the ${\tiny \yng(1,1)}$  representation of $\SU(4)$ at each end of the chain (see Fig.~\ref{fig:PhaseDiag-BLBQ}). This phase corresponds to the $n_{\text{top}}=2$ $\PSU(4)$ SPT phase of the spin model \eqref{eqn:SU4-20-Heisenberg}.

When $\theta < \theta_{\text{R}}$ ($\delta < 0$), there are two competing relevant operators $\gamma$ and $\delta$.  As $\gamma$ is more relevant, the twofold degeneracy of the dimerized phase, characterized by $ g= \pm I$ at $\gamma=0$,  is immediately lifted upon introducing  a small nonzero bond alternation $\gamma$ ($| \gamma | \ll 1$); depending on the sign of $\gamma$, one of the two singlet states is stabilized.  We thus conclude that the quantum phase transition between the $n_{\text{top}}=2$ $\PSU(4)$ SPT phase (for $\gamma<0$) and the trivial singlet phase (for $\gamma>0$) is generically first-order for $\theta < \theta_{\text{R}}$, becoming continuous at $\theta = \theta_{\text{R}}$ where it belongs to  the $\SU(4)_1$ universality class with central charge $c=3$.

Note that this is very different from the picture in the original Hida construction \cite{Hida-92}, where only a single relevant operator (corresponding to bond alternation $\gamma$) is involved, and setting $\gamma=0$ is sufficient to tune the system onto the $\SU(2)_{1}$ criticality.  Rather the situation here resembles the field-driven phase transition in the two-dimensional Ising model below and at the critical temperature,\footnote{%
The critical point and the low-temperature ferromagnetic phase (at zero field) correspond to the integrable Reshetikhin point $\theta=\theta_{\text{R}}$ and the dimerized phase for $\theta < \theta_{\text{R}}$, respectively.}
where we need to tune two parameters (field and temperature) to reach the criticality.

The above result is consistent with the conjecture of Ref.~\onlinecite{Verresen-M-P-17}, which states that if a continuous phase transition occurs between a 1D SPT phase with $d$-dimensional edge-state and a trivial phase, the conformal field theory describing the critical point must have a central charge $c \ge \log_2 d$ (here $d=6$).

Note that the non-degenerate trivial phase here (in which spins are locally quenched) is different from what has been considered in Ref.~\cite{Nonne-M-C-L-T-13},
where a quantum phase transition between the same $n_{\text{top}}=2$ SPT phase and a doubly degenerate spin-Peierls phase is discussed.
Therefore, the nature of the transitions can be very different from each other (first order here and continuous with the $\SU(4)_{2}$ universality
in Ref.~\cite{Nonne-M-C-L-T-13}).

\subsubsection{Majorana-fermion approach}
\label{sec:majorana}

The analysis of the effect of bond alternation $J_{p} \neq -1$ (the $\gamma$ perturbation) in the $\mathcal{C}$-breaking phase is more delicate. To investigate this region, it is more convenient to move to a fermionic free-field representation of the action \eqref{WZWintfull} by exploiting the equivalence $\SO(6) \cong \SU(4)/\mathbb{Z}_2$  as well as the conformal embedding $\mathfrak{su}(4)_1 \sim \mathfrak{so}(6)_1$ .
In Ref. \onlinecite{Assaraf-A-B-C-L-04}, it has been shown that model \eqref{eqn:BLBQ-Hida-ham} with $\theta=0$ and $J_p = - 1$, i.e., the $\SU(4)$ Heisenberg spin chain in fully antisymmetric self-conjugate representation, can be described in terms of six non-interacting massive Majorana fermions:
\begin{equation}
{\cal H}_{\text{M}}  = - \frac{iv}{2} \sum_{a=1}^{6} \left(\xi^{a}_{\text{R}} \partial_x  \xi^{a}_{\text{R}} - \xi^{a}_{\text{L}} \partial_x  \xi^{a}_{\text{L}} \right)
- i m\sum_{a=1}^{6} \xi^{a}_{\text{R}} \xi^{a}_{\text{L}} \; ,
\label{majoadjoint}
\end{equation}
where $\xi^{a}_{\text{R/L}}$ are the right/left moving Majorana fermions.

When the mass of the Majorana fermions in Eq.~\eqref{majoadjoint} is positive $m > 0$, a dimerized phase shows up \cite{Assaraf-A-B-C-L-04,Tu-O-11}.  In this phase, the underlying six 1D Ising models in transverse fields corresponding to the Majorana fermions are in their disordered phase, in which the Ising disorder operator for each species $a\,(=1,\ldots,6)$ condenses: $\langle \mu_a \rangle \ne 0$. As the dimerization order parameter \eqref{Sdimer} is expressed in terms of the six disorder operators $\{ \mu_a \}$ as:
\begin{equation}
 {\cal O}_{\text{D}}   \sim \prod_{a=1}^{6} \mu_a \; ,
\label{dimermajorana}
\end{equation}
$\langle {\cal O}_{\text{D}}  \rangle \ne 0$ results for $m >0$.  Therefore, we may conclude that $m>0$ in the dimerized phase $\theta < \theta_{\text{R}}$
(i.e., when $\epsilon = \theta - \theta_{\text{R}} <0$).

Increasing $\theta$ across $\theta_{\text{R}}$ changes the value of the Majorana mass $m$, which is fine-tuned to zero at the integrable Reshetikhin point $\theta = \theta_{\text{R}}$ leading to an emerging $\SU(4)_1\,[\cong \Spin(6)_{1}]$ quantum criticality with the central charge $c= 6 \times1/2 = 3$.  Since $m \propto - \epsilon$, the deviation from $\theta_{\text{R}}$ linearly opens a gap as $m \sim ( \theta_{\text{R}} - \theta )$, which means
that the gap exponent is given by $\nu =1$ (up to possible logarithmic corrections).

When $\theta > \theta_{\text{R}}$, on the other hand, $m < 0$ and the system enters a new fully gapped phase where the Ising order operators $\sigma_a$ condense: $\langle \sigma_a \rangle \ne 0$, while $\langle \mu_a \rangle =0$ \cite{Tu-O-11}.  Then, the dimerization operator \eqref{dimermajorana} vanishes, while the $\mathcal{C}$-breaking order parameter \eqref{Corder}, which is written as \cite{Tu-O-11}:
\begin{equation}
 {\cal O}_{\mathcal{C}}   \sim \prod_{a=1}^{6} \sigma_a \; ,
\label{Cmajorana}
\end{equation}
condenses $\langle {\cal O}_{\mathcal{C}}  \rangle \ne 0$, signaling the formation of the $\mathcal{C}$-breaking phase with two-fold ground-state degeneracy.  As discussed in Appendix \ref{sec:AppendixB},
this Majorana formulation can also describe the edge states in the $\mathcal{C}$-breaking phase. In a semi-infinite system, one ground-state has an edge state in the ${ \bf 4}$ representation of $\SU(4)$ whereas the second, related to the first one by $\mathcal{C}$, hosts an edge state in the ${\bar{ \bf 4}}$ representation.

Within this Majorana fermion approach, we can also investigate the effect of weak bond alternation in the vicinity of the $\SU(4)_1$ point in close parallel to
the first approach. Using Eqs.~\eqref{majoadjoint} and \eqref{dimermajorana}, the effective Hamiltonian density which controls the behavior of the BLBQ SO(6) Hida model \eqref{eqn:BLBQ-Hida-ham} near the Reshetikhin point $J_p = - 1$ and $\theta = \theta _{\text{R}}$ reads as follows
\begin{equation}
\begin{split}
{\cal H}_{\text{eff}}  =&  - \frac{iv}{2} \sum_{a=1}^{6} \left(\xi^{a}_{\text{R}} \partial_x  \xi^{a}_{\text{R}} - \xi^{a}_{\text{L}} \partial_x  \xi^{a}_{\text{L}} \right)  \\
& - i m \sum_{a=1}^{6} \xi^{a}_{\text{R}} \xi^{a}_{\text{L}} - \gamma \prod_{a=1}^{6} \mu_a \; ,
\end{split}
\label{majohida}
\end{equation}
which represents the Majorana description of the perturbed WZNW model \eqref{WZWintfull} without the current-current interaction. In Eq.~\eqref{majohida}, one has $m >0$ (respectively $m <0$) for $\theta < \theta _{\text{R}}$ (respectively $\theta > \theta _{\text{R}}$). The two strongly relevant perturbations $\sum_{a=1}^{6} \xi^{a}_{\text{R}} \xi^{a}_{\text{L}}$ and $\prod_{a=1}^{6} \mu_a$ have the scaling dimension $1$ and $3/4$,  respectively, and the disorder operator $\mu_a$ and the order operator $\sigma_a$ are the primary fields with dimension $1/8$. In the regime $m >0$ ($\theta < \theta_{\text{R}}$), the two terms in Eq.~\eqref{majohida} do not compete, and the explicit dimerization operator \eqref{dimermajorana} just lifts the degeneracy by choosing the favorable dimerization pattern depending on the sign of $\gamma$ [see Eq.~\eqref{dimermajorana}].   All the results obtained so far are in full agreement with those in Sec. \ref{sec:contlimitmodel2}.

In stark contrast,  the two strongly relevant terms in Eq.~\eqref{majohida} compete when
$m <0$, each of which opens a mass gap leading to very different ground states: the first term with $m<0$ favors the two-fold-degenerate $\mathcal{C}$-breaking phase with $ \langle \sigma_a \rangle  \ne 0 $, while the second tends to stabilize a non-degenerate singlet phase in which the six disorder operators condense:
$ \langle \mu_a \rangle \ne 0$.  The competition between these two antagonistic relevant operators may lead to a quantum critical point where the conformal invariance is restored with a central charge $c_{\text{IR}} <3$ as enforced by the $c$-theorem \cite{Zamolodchikov-c-86}.

The nature of the quantum phase transition in the model  \eqref{majohida} has been analyzed recently for $N$ species of Majorana fermions \cite{Fuji-C-D-L-26}. A first-order phase transition has been found when $N \ge 4$, whereas it is continuous for $N=2$ and $3$, belonging respectively to the Ising and four-state Potts universality classes \cite{Fabrizio-G-N-00,Wang-N-00}.  Therefore, one concludes that in our case (i.e., $N=6$), the competition of the two relevant interactions leads to a first-order transition between the two-fold degenerate $\mathcal{C}$-breaking phase and the non-degenerate $n_{\text{top}}=2$ SPT phase (respectively the trivial singlet phase) when $m<0$ (i.e., $\theta > \theta_{\text{R}}$) and $\gamma < 0$ (respectively $\gamma > 0$).

\subsection{Continuum limit descriptions around the \boldmath{$\SU(6)$} Sutherland point \boldmath{$\theta = \pi/4$}}
\label{sec:contlimitmodel2SU(6)}
In this subsection, we first construct another continuum limit of the model \eqref{eqn:BLBQ-Hida-ham} by exploiting the existence of a second integrable
point at $J_{p}= -1$ and $\theta = \pi/4$ (marked ``Sutherland'' in Fig.~\ref{fig:PhaseDiag-BLBQ}) which corresponds to the SU(6) Sutherland model \cite{Sutherland-75} with the SU(6)$_1$
quantum criticality (see Sec. \ref{sec:SU6-points}).  We then investigate the vicinity of this quantum critical point along
two directions: (i) first by changing $\theta$ around $\pi/4$ with $J_{p}= -1$ (uniform line) fixed, and (ii) second, by varying bond alternation $J_{p}$
along the SU(6) line $\theta = \pi/4$.

\subsubsection{Uniform chain line $J_{\text{p}}= -1$}
\label{sec:contlimitmodel2SU(6)-uniform}
We first consider the uniform chain $J_{\text{p}}= -1$ and explore the close vicinity
of $\theta=\pi/4$: $\theta = \pi/4 + \epsilon$ with $|\epsilon |  \ll 1$. The Hamiltonian \eqref{eqn:BLBQ-Hida-ham} at $\theta=\pi/4$ is equivalent to the integrable $\SU(6)$ Sutherland model (\ref{eqn:SU6-Sutherland}) \cite{Sutherland-75}, which is described at low energies by the level-1 $\SU(6)$ WZNW model with central charge $c=5$ perturbed by a marginally irrelevant current-current interaction \cite{Affleck-88}.

As any hermitian operators acting on a six-dimensional space can be expanded in the $\SU(6)$ generators, the $\SU(4)$-symmetric Hamiltonian \eqref{eqn:BLBQ-Hida-ham} can be expressed in a bilinear form of the $\SU(6)$ generators $T_{n}^{A}$ ($A=1,\ldots,35$) in the defining representation ($\mathbf{6}$).
In particular, the model \eqref{eqn:BLBQ-Hida-ham} along the uniform line $J_{p}= -1$ can be written as\footnote{%
The generators $T^{A}$ are normalized as: $\text{Tr}(T^{A} T^{B} ) = \delta^{AB}/2$.}
\begin{equation}
\begin{split}
{\cal H}_{\text{BLBQ}}  =& 2(2 \cos \theta - \sin \theta) \sum_{n} \sum_{ A \in \text{SO(6)}} T_{n}^{A} T_{n+1}^{A}
 \\
& + 2 \sin \theta \sum_{n} \sum_{ A \notin \text{SO(6)}} T_{n}^{A} T_{n+1}^{A} \;  ,
\end{split}
\label{BLBQSU(6)}
\end{equation}
so that at $\theta= \pi/4$ we recover the SU(6) Sutherland model \eqref{eqn:SU6-Sutherland}
with $\mathcal{P}_{\text{SU(6)}} (i,i+1) = 2 \sum_{A=1}^{35} T_i^{A} T_{i+1}^{A} + 1/6$ up to a constant.

The low-energy approach to model (\ref{BLBQSU(6)}) can be obtained by performing the continuum limit
of the SU(6) Sutherland model which is described by the SU(6)$_1$ CFT \cite{Affleck-88}. The lattice SU(6) spin operators can be expressed in terms of the  SU(6)$_1$  chiral currents $J^{A}_{\text{R,L}}$ and the SU(6) WZNW $g$ matrix field with scaling dimension $5/6$ \cite{Affleck-88,Itoi-K-97,Assaraf-A-C-L-99,James-K-L-R-T-18}:
\begin{equation}
\begin{split}
T^{A}_{n}/a_0 \simeq & J^{A}_{\text{L}} (x) +  J^{A}_{\text{R}} (x) +
 \left\{   \be^{ i \frac{ \pi}{3 a_0}x }
 i  \lambda   \;  \mathrm{Tr} [ g(x)  T^A ]  + \text{H.c.}  \right\} \\
 & + \sum_{p=2}^{4} \be^{ i \frac{ \pi p}{3 a_0}x } n_{p}^{A},
\end{split}
\label{spinopSU6}
\end{equation}
where $ \lambda$ is a non-universal constant, and $g(x)$ appearing in the first oscillating term is the primary field of the $\SU(6)_{1}$ CFT transforming
under $\mathbf{6}$.

On top of the ordinary $2\pi/(6 a_0)$-oscillation specific to the $\SU(6)$ systems,
there are also higher-harmonics in the decomposition \eqref{spinopSU6} that are related to the $\SU(6)_1$ primary fields $\Phi_{p}$ ($p=2,3,4$) as
\begin{equation}
 n_{p}^{A} := i \alpha_p  \; {\rm Tr} ( \Phi_{p} T_p^A)  \; .
\label{spinopprimarySU6}
\end{equation}
The primary fields $\Phi_{p}$ have the scaling dimensions $p(6-p)/6$ and transform in the fully antisymmetric representations of $\SU(6)$ represented
by the Young diagrams with a single column and $p$ rows, and $T_p^A$ are the $\SU(6)$ generators in the same representation ($\{ \alpha_p \}$ are the corresponding non-universal constants).   By the hermiticity of $\mathcal{S}^{A}_{n}$, the higher-harmonics of the spin operator \eqref{spinopSU6} satisfy the constraints:
$n_{\text{s}, p}^{A \dagger} = n_{\text{s}, 6-p}^{A}$.

The low-energy effective theory for the $\SU(6)$ Sutherland model \eqref{BLBQSU(6)} is given by \cite{Affleck-88}:
\begin{equation}
\begin{split}
{\cal H}_{\text{BLBQ}} (\theta=\tfrac{\pi}{4})  =&  \frac{2\pi v}{7} \sum_{A=1}^{35} \left( :J^{A}_{\text{L}} J^{A}_{\text{L}}: +
:J^{A}_{\text{R}} J^{A}_{\text{R}}: \right)  \\
& - \lambda_{\rm cc} \sum_{A=1}^{35} J^{A}_{\text{L}} J^{A}_{\text{R}} ,
\end{split}
\label{SutherlandSU(6)cont}
\end{equation}
with $ \lambda_{\rm cc} >0$ so that the current-current perturbation is marginally irrelevant.

\begin{figure}[htb]
\begin{center}
\includegraphics[scale=0.55]{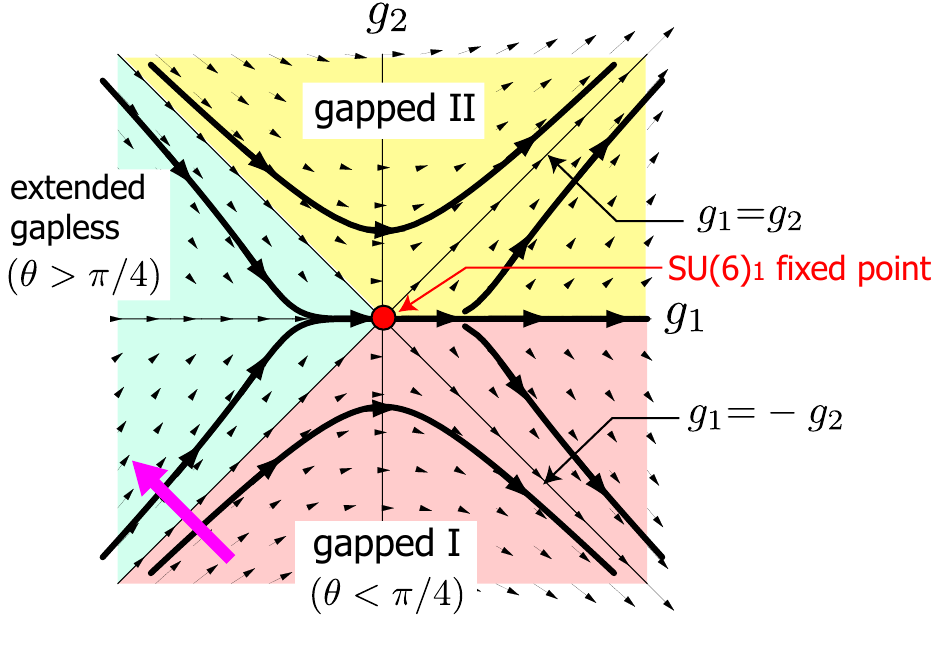}
\end{center}
\caption{Renormalization-group flow of the one-loop RG equations \eqref{eqn:1loopRG}.
There are three phases (i) an extended gapless phase which is described by $\mathrm{SU}(6)_{1}$
WZNW CFT, (ii) a gapped phase ({\em gapped I}), as well as (iii) another gapped phase ({\em gapped II})
with broken translation symmetry [which does not appear in the phase diagram of the model \eqref{eqn:BLBQ-Hida-ham}].
A thick magenta arrow indicates how the system moves when we change the sign of $\epsilon$
from negative ($\theta < \pi/4$) to positive ($\theta> \pi/4$).
\label{fig:IK-flow}}
\end{figure}

In the vicinity of the $\SU(6)$ Sutherland point $ \theta \rightarrow   \pi/4 + \epsilon$ with $|\epsilon |  \ll 1$, one can
derive a continuum description of the BLBQ model \eqref{BLBQSU(6)} using the expression \eqref{spinopSU6}:
\begin{equation}
\begin{split}
{\cal H}_{\text{BLBQ}}  =&  \frac{2\pi v}{7} \sum_{A=1}^{35} \left( :J^{A}_{\text{L}} J^{A}_{\text{L}}: +
:J^{A}_{\text{R}} J^{A}_{\text{R}}: \right)  \\
& + g_1 \sum_{ A \in \text{SO(6)}}  J^{A}_{\text{L}} J^{A}_{\text{R}} +
g_2 \sum_{ A \notin \text{SO(6)}} J^{A}_{\text{L}} J^{A}_{\text{R}},
\end{split}
\label{BLBQSU(6)cont}
\end{equation}
with $g_1= - \lambda_{\rm cc} - 3 \sqrt{2}\, \epsilon$ and $g_2 = -\lambda_{\rm cc} + \sqrt{2}\, \epsilon$.
Unlike \eqref{WZWintfull} in the case of the Reshetikhin point ($\theta=\theta_{\text{R}}$), the model \eqref{BLBQSU(6)cont} contains only marginal current-current perturbations and no strongly relevant perturbation.  The situation is very similar to that in the spin-1 BLBQ model close
to the $\SU(3)$ Sutherland point analysed in Ref. \onlinecite{Itoi-K-97}. The one-loop RG equations of the model \eqref{BLBQSU(6)cont} have been derived in
Ref.~\onlinecite{Lecheminant-T-06-SDSG}:
\begin{equation}
\begin{split}
{\dot g}_1 &= \frac{g_1^2}{2\pi}  +  \frac{g_2^2}{\pi}  , \\
{\dot g}_2 & = \frac{3}{2\pi} g_1 g_2 \;  .
\end{split}
\label{eqn:1loopRG}
\end{equation}
The RG flow is shown in Fig~\ref{fig:IK-flow}, from which we can read off the phase structure near the $\SU(6)$ Sutherland point $\theta=\pi/4$.

For the initial conditions corresponding to the uniform (i.e., $J_{p}= -1$) BLBQ model \eqref{eqn:BLBQ-Hida-ham}
with $\theta = \pi/4 + \epsilon$,  we have two different phases, (i) an {\em extended gapless phase}
($\epsilon>0$, shown by cyan in Fig.~\ref{fig:IK-flow}) which belongs to the $\SU(6)_1$ WZNW universality class\footnote{%
Since there is a conformal embedding $\mathrm{SU}(4)_{2} \subset \mathrm{SU}(6)_{1}$,
the extended gapless phase can be alternatively described by the $\mathrm{SU}(4)_{2}$ CFT with a non-diagonal
modular invariant which corresponds to a diagonal one for the $\mathrm{SU}(6)_{1}$ CFT \cite{Abolhassani-A-94}.},
and a phase with ($\epsilon < 0$, {\em gapped I}
shown by pink in Fig.~\ref{fig:IK-flow}) whose physical properties in the far infrared regime are governed by the outgoing flow
along the line $g_1 = -  g_2 = g^{*} >0$. Along that line, the IR Hamiltonian takes the following form:
\begin{equation}
\begin{split}
& {\cal H}^{\rm IR}_{\text{BLBQ}}  =  \frac{2\pi v}{7} \sum_{A=1}^{35} \left( :J^{A}_{\text{L}} J^{A}_{\text{L}}: +
:J^{A}_{\text{R}} J^{A}_{\text{R}}: \right)  \\
& + g^{*} \left( \sum_{ A \in \text{SO(6)}}  J^{A}_{\text{L}} J^{A}_{\text{R}} - \sum_{ A \notin \text{SO(6)}} J^{A}_{\text{L}} J^{A}_{\text{R}} \right) \\
&  =  \frac{2\pi v}{7} \sum_{A=1}^{35} \left( :\tilde{J}^{A}_{\text{L}} \tilde{J}^{A}_{\text{L}}: +
: \tilde{J}^{A}_{\text{R}} \tilde{J}^{A}_{\text{R}}: \right)
+ g^{*} \sum_{A=1}^{35}  \tilde{J}^{A}_{\text{L}} \tilde{J}^{A}_{\text{R}}  \;.
\end{split}
\label{BLBQSU(6)IR}
\end{equation}
In passing to the last line, we have performed a duality transformation on the chiral-left current $\{ J_{\text{L}}^{A} \}$ \cite{Boulat-A-L-09}:
\begin{equation}
\begin{split}
J_{\text{L}}^{A} &\rightarrow  {\tilde J}_{\text{L}}^{A}  =
\left\{
    \begin{array}{cl}
       J_{\text{L}}^{A}  &  (\text{$A \in $ antisymmetric ($\SO(6)$) parts}),\\
      -J_{\text{L}}^{A}  &  (\text{$A \notin$ $\SO(6)$}) \; ,
    \end{array}\right.
\\
J_{\text{R}}^{A} &\rightarrow  {\tilde J}_{\text{R}}^{A}  = J_{\text{R}}^{A} .
\end{split}
\label{currentrans}
\end{equation}
The model \eqref{BLBQSU(6)IR} is (the non-Abelian sector of) the chiral  $\SU(6)$ Gross-Neveu model or the non-Abelian Thirring model
which is a massive integrable field theory when $g^{*}>0$  \cite{Andrei-L-80}.  We thus deduce that along the uniform line
 $J_{p}= -1$ and $\theta < \pi/4 $,  a spectral gap opens.
Note that the same effective Hamiltonian \eqref{BLBQSU(6)IR} (after the duality) describes the flow along
the line $g_{1} =g_{2} \, (>0)$, which dictates the low-energy behavior in another gapped phase ({\em gapped II}, shown by yellow in Fig.~\ref{fig:IK-flow}),  which does not appear in the phase diagram of the lattice model \eqref{eqn:BLBQ-Hida-ham}.

 Being non-local, the duality transformation \eqref{currentrans} drastically changes the ground-state degeneracy, although it leaves the current algebra intact.
 As is shown in Appendix~\ref{sec:Appendix-GSD}, the latter phase ({\em gapped I}) has two-fold ground-state degeneracy
 and is identified with the $\mathcal{C}$-breaking phase found in Ref.~\cite{Affleck-A-M-R-91}, while the Hamiltonian with $g_{1}=g_{2}\,(>0)$ has six degenerate ground states.

\subsubsection{$J_{p} \ne -1$ and $\theta = \pi/4$}
\label{sec:trimerization-by-QFT}

We now investigate the effect of an explicit bond alternation directly at the $\SU(6)$ point ($\theta = \pi/4$) within this low-energy approach. In this respect, we consider the BLBQ model (\ref{eqn:BLBQ-Hida-ham}) with $J_p = - 1 + \eta$
and $\theta = \pi/4$, with $|\eta |  \ll 1$.  Using the continuum expression \eqref{spinopSU6}, one gets the low-energy Hamiltonian density:
\begin{equation}
\begin{split}
& {\cal H}_{\text{BLBQ}} \left( \theta = \tfrac{\pi}{4},J_p = - 1 + \eta \right) \\
& \simeq   \frac{2\pi v}{7} \sum_{A=1}^{35} \left(
:J^{A}_{\text{L}} J^{A}_{\text{L}}: +  :J^{A}_{\text{R}} J^{A}_{\text{R}}: \right)  \\
& \quad
+ B \eta \; \mathrm{Tr} ( \Phi_{3}) -  \lambda^{\prime}_{\rm cc}  \sum_{A=1}^{35} J^{A}_{\text{L}} J^{A}_{\text{R}} ,
\end{split}
\label{trimercont}
\end{equation}
where $B$ is a non-universal constant.  The $\SU(6)_1$ primary field $\Phi_{3}$ transforming as the fully antisymmetric self-conjugate irrep of $\SU(6)$ is the most relevant non-oscillating perturbation with scaling dimension $3/2$.
We expect that whatever the sign of $\eta$, this operator opens a gap ($\sim |\eta|^{2}$) up to logarithmic corrections which stem from the presence of the marginally-irrelevant current-current perturbation in Eq.~\eqref{trimercont} \cite{Affleck-G-S-Z-89,Majumdar_2002}.

To find the nature of the fully gapped phase, we first express the strongly relevant perturbation $\mathrm{Tr} ( \Phi_{3})$ in terms of the SU(6)$_1$ WZNW $g$ field in Eq.~\eqref{spinopSU6}:
\begin{equation}
\begin{split}
& {\cal H}_{\text{BLBQ}} \left( \theta \simeq \tfrac{\pi}{4},J_p = - 1 + \eta \right) \\
& \simeq   \frac{2\pi v}{7} \sum_{A=1}^{35} \left(
:J^{A}_{\text{L}} J^{A}_{\text{L}}: +  :J^{A}_{\text{R}} J^{A}_{\text{R}}: \right)  \\
& \quad
+ \frac{B \eta}{6} \; \left\{ \left( {\rm Tr} (g)\right)^3  - 3 \; {\rm Tr} (g) {\rm Tr} (g^2) + 2 \;  {\rm Tr} (g^3) \right\}  \; .
\end{split}
\label{trimercontbis}
\end{equation}
The ground-state degeneracy of the fully gapped phase can be deduced by classically minimizing the last term in Eq.~\eqref{trimercontbis}.
To this end, we consider the following parametrization of the six-by-six matrix $g\, (\in \SU(6))$:
\begin{equation}
g = U \; {\rm diag} (e^{i\theta_1}, e^{i\theta_2}, e^{i\theta_3}, e^{i\theta_4},  e^{i\theta_5},e^{i\theta_6}) \; U^{\dagger},
\label{su6gmatrix}
\end{equation}
with $\{ \theta_{i} \}$ obeying the constraint $\sum_{i=1}^{6} \theta_i = 0 \; {\rm mod} \; 2 \pi$, and $U$ belonging to $\U(6)$.
The minimization leads to the following two sets of three solutions  depending on the sign of $\eta$:
\begin{equation}
g =
\begin{cases}
 \be^{i \pi/3} I_6, \; - I_6, \;  \be^{- i \pi/3} I_6 & \text{if $\eta > 0$}   \\
 \be^{i 2 \pi/3} I_6, \; I_6, \; \be^{- i 2\pi/3} I_6  &  \text{if $\eta < 0$}  \;  ,
\end{cases}
\label{trimermin}
\end{equation}
so that the ground-state degeneracy is always three. It signals the formation of a trimerized phase at $\theta= \pi/4$
when one slightly deviates away from the uniform line to either side of the $\SU(6)_1$ Sutherland critical point.

\begin{figure}[htb]
\begin{center}
\includegraphics[width=\linewidth,clip]{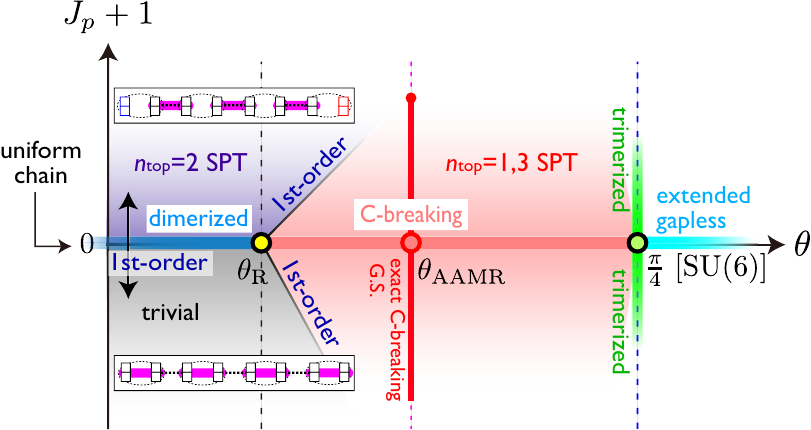}
\end{center}
\caption{Phase structure around the two integrable points $\theta=\theta_{\text{R}}$ (Reshetikhin point) and $\pi/4$ [$\SU(6)$ Sutherland point]
on the uniform line $J_{p}= -1$ predicted by the low-energy effective field theories.  For $\theta=\theta_{\text{AAMR}}\,(\approx 0.187\pi)$ and $J_{p}+1<1$, the two $\mathcal{C}$-breaking states shown in Fig.~\ref{fig:AAMR-on-Hida} are the exact ground states. Phase transitions are generically first-order, except at $\theta=\theta_{\text{R}}$ and $\theta=\pi/4$ on the $J_{p}=-1$ line (uniform chain) where continuous quantum phase transitions of $\SU(4)_{1}$ and $\SU(6)_{1}$ universality occur, respectively.   Except the $J_{p}= -1$ line, the first-order phase boundaries are schematic.
\label{fig:PhaseDiag-EFT}}
\end{figure}

We summarize the main results obtained in this section in Fig.~\ref{fig:PhaseDiag-EFT}.

\section{Numerical calculations}
\label{sec:dmrg}

We now move to a numerical investigation of this model using the MPS framework \cite{schollwoeck-11,Cirac2021}. We use iDMRG \cite{McCulloch2008,Vanderstraeten2019} with an explicit encoding of the $\SU(N)$ symmetry, providing the most natural and efficient parametrization of the ground state directly in the thermodynamic limit. Simulations have been done using software packages \cite{TensorKit2025, mpskitjl} with generic non-abelian symmetry support. The accuracy of these MPS ground-state approximations is systematically controlled by the bond dimension or truncation threshold. Typically, we discard all Schmidt values below $10^{-s}$ (the discarded weight, i.e. the sum of their squares, is thus much smaller than $10^{-s}$) with $s$ varying from 3 to 7 depending on the parameters, which allows us to keep an equivalent of up to $\chi \simeq 165,000$ states of a usual U(1) DMRG simulation at our most demanding point. Also, we need to choose a unit cell for the infinite MPS (iMPS) and we have worked typically with $N_\mathrm{cell}=4$ (for $-3\pi/4<\theta<\pi/4$) or 6 (for $\theta \in [\pi/4,\pi/2]$) depending on the nature of the phase.

Two further technical ingredients have been used in our simulations.
First, depending on the topological classes $n_{\text{top}}\, (=0,1,2,3)$ considered, we can fix the $\SU(4)$ irreps occurring in the virtual space, in the sense that they only involve a certain number of boxes (mod 4) in their Young diagram representations.
This enables us to investigate the nature of  $n_{\text{top}}$ $\PSU(4)$ SPT phase, by identifying the irrep content of the edge states, and we refer to Ref.~\onlinecite{Capponi-D-L-T-V-25} for a more precise description of this procedure. Second, correlation lengths are obtained from the (irrep-resolved) transfer matrix spectrum: $\xi$ is extrapolated to infinite $\chi$ using the gap $\delta$ between the two largest transfer-matrix eigenvalues of a given SU(4) symmetry sector~\cite{Rams2018}.
Last, we remind that, for $J_p<0$, there is an exact symmetry when performing $J_p \rightarrow 1/J_p$, see Sec.~\ref{sec:Jp-inversion}, which is equivalent to a one-site translation, hence exchanging trivial and nontrivial phases.
\subsection{Uniform chain \boldmath{$J_p=-1$}}
\label{sec:num_uniform}
The uniform case has been analysed in detail~\cite{Affleck-A-M-R-91} and already discussed in Sec.~\ref{sec:uniform}. We have numerically confirmed their predicted phase diagram, with the only modification that the SU(6) critical phase extends for all $\theta \in [\pi/4,\pi/2)$.

\begin{figure}
\includegraphics[width=\linewidth,clip]{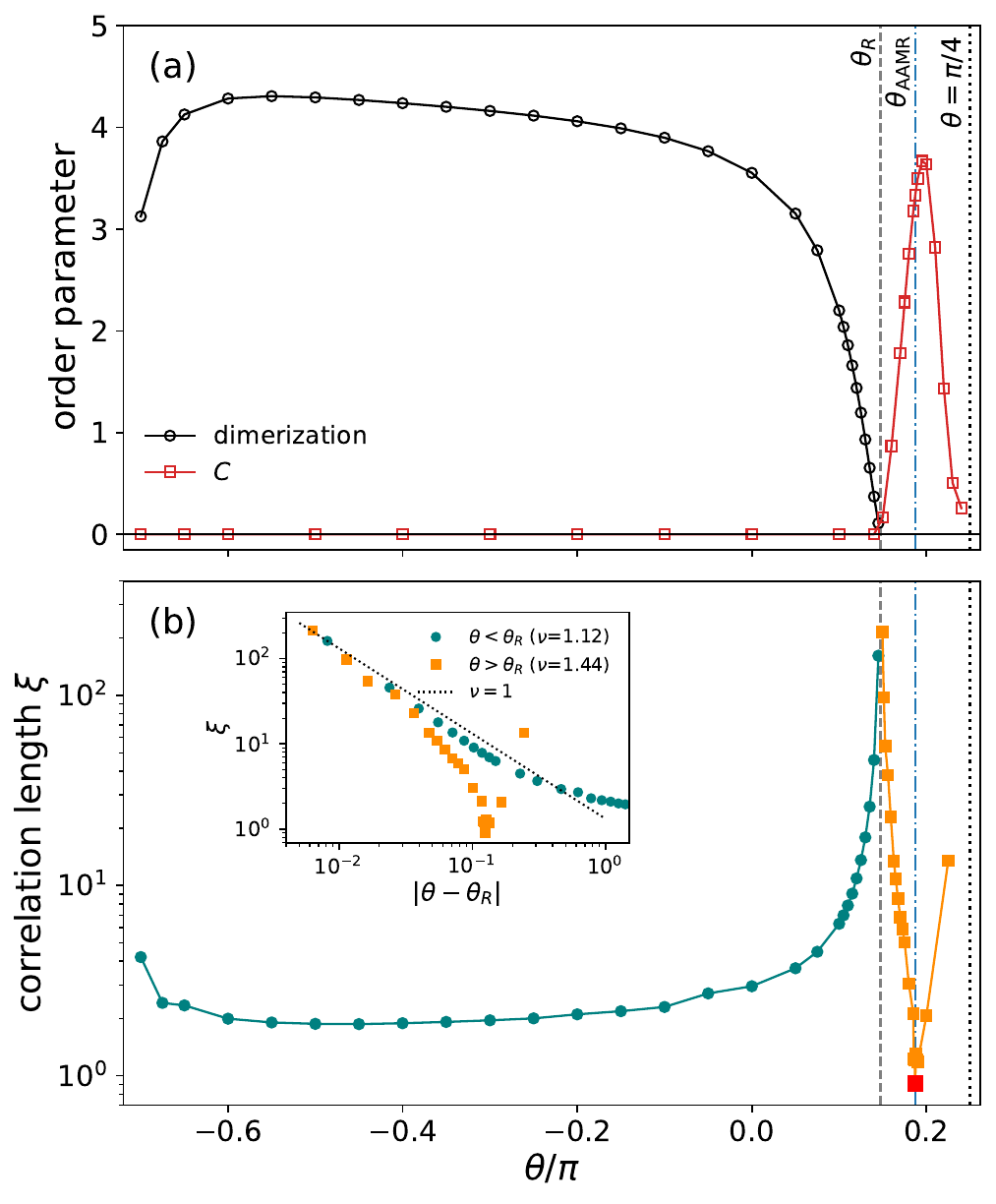}
\caption{Numerical data obtained from iDMRG in the uniform case $J_p=-1$, see text for details. (a) Local order parameters (dimerization and ${\cal C}$-breaking) vs $\theta$. (b) Correlation length vs $\theta$ obtained after extrapolation, see text. Vertical lines mark $\theta_{\text{R}}$ (dashed), $\theta_{\text{AAMR}}$ (dash-dotted) and $\theta=\pi/4$ (dotted), where the ${\cal C}$-breaking phase terminates. Inset: power-law divergences on both sides of the integrable $\theta_R$ point are compatible with a predicted critical exponent $\nu=1$.
}
\label{fig:dmrg_uniform}
\end{figure}

In Fig.~\ref{fig:dmrg_uniform}(a), we present some numerical data obtained from (i) the dimerization, measured
as the difference between successive bond energies [see Eq.~\eqref{Sdimer}], (ii) the ${\cal C}$-breaking order parameter:
\begin{equation}
 C=|\langle O_{\cal C}(i)\rangle-\langle O_{\cal C}(i+1)\rangle|,
 \label{Corderparameternum}
 \end{equation}
 where $O_{\cal C}(i)$ is given by Eq. (\ref{Cbreaking}).
 It is clear that the dimerized phase exists for $\theta \in (-3\pi/4,\theta_{\text{R}})$ and the ${\cal C}$-breaking one for $\theta \in (\theta_{\text{R}},\pi/4)$.
 Note that for $\theta= \theta_\text{AAMR}$, we recover the exact result $C=10/3$ from Ref.~\onlinecite{Affleck-A-M-R-91}, which is valid for any $J_p<0$.

Fig.~\ref{fig:dmrg_uniform}(b) shows the extrapolated correlation length $\xi$ across the full nontrivial $\theta$ range. As expected, $\xi$ is finite and small deep in the symmetry broken phases (dimerized or ${\cal C}$-breaking). At $\theta_\text{AAMR}$, the ground state is given by a simple $\chi=4$ MPS so that no extrapolation is needed and we recover the exact value $\xi=1/\ln 3$. The cusp which is observed around this particular point is genuine: the Hamiltonian is no longer a projector onto $\mathbf{20}$ irrep, and the transfer matrix spectrum now contains a leading eigenvalue in the $\mathbf{20}'$ irrep, thus providing a discontinuous change in $\xi$. Approaching the Reshetikhin point [$\theta = \theta_{\text{R}} = \tan^{-1}(1/2)$] from both sides, we find that $\xi$ diverges, with an exponent close to the predicted value $\nu=1$  of the field-theory analysis of Sec.~\ref{sec:oddN1}, corresponding to the opening of a spectral gap by a relevant operator
[the $\delta$-term in \eqref{WZWintfull}, or the Majorana mass term in \eqref{majoadjoint}]
with scaling dimension one. We attribute the small numerical discrepancies to the logarithmic corrections expected from the marginal current-current interaction in Eq.~\eqref{WZWintfull};
within our resolution, the data on both sides of $\theta_{\text{R}}$ are thus fully consistent with the field-theory analysis of Sec.~\ref{sec:oddN1}.

\begin{figure}
\includegraphics[width=\linewidth,clip]{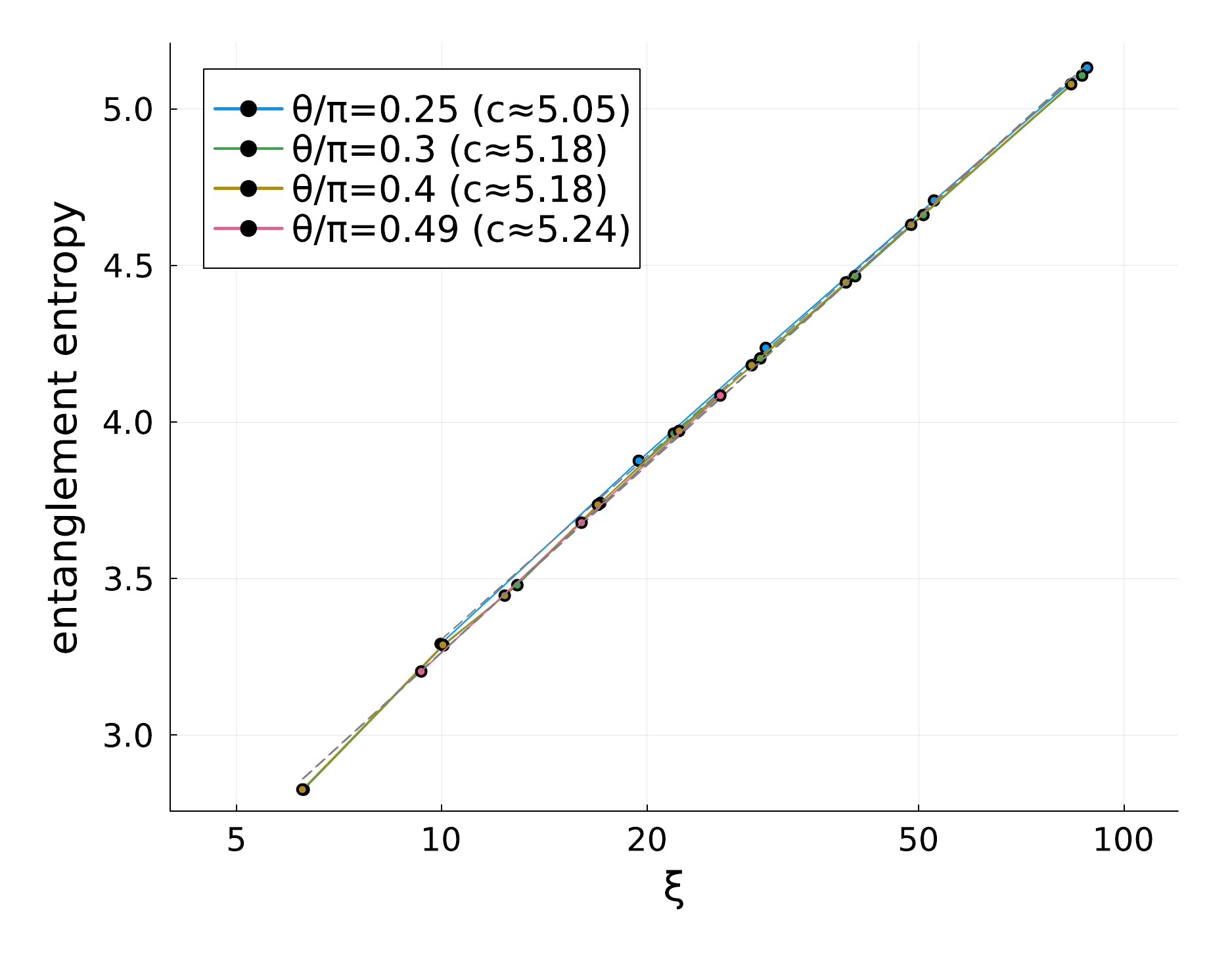}
\caption{Half-system entanglement entropy vs correlation length $\xi$ in the emerging SU(6) regime $1/4 \leq \theta/\pi < 1/2$ with $J_p=-1$. All data are compatible with the expected central charge $c=5$.}
\label{fig:dmrg_entropy}
\end{figure}

When increasing $\theta$ further, beyond the SU(6) point $\theta=\pi/4$, our data on entanglement entropy scaling are compatible with an emergent SU(6) regime for all $\theta \in [\pi/4,\pi/2)$ with central charge $c=5$, when fitting with the Calabrese-Cardy \cite{Calabrese-C-04} formula $S=\frac{c}{6}\ln \xi + \mathrm{const}$, see Fig.~\ref{fig:dmrg_entropy}. This provides a direct numerical evidence of the extended SU(6)$_1$ regime for $\pi/4 \le \theta < \pi/2$, which has been also obtained numerically in Ref.~\onlinecite{Cai-J-Z-25}, albeit with a smaller bond dimension and less reliable fits. Approaching the microscopic SU(6) point from below, $\xi$ grows very fast [see Fig.~\ref{fig:dmrg_uniform}(b)], which is consistent with the Berezinskii-Kosterlitz-Thouless (BKT) behavior expected from the marginally irrelevant RG flow of Sec.~\ref{sec:contlimitmodel2SU(6)}, which predicts a gap behavior $\Delta\propto\xi^{-1}\propto\exp\!\left(-b/\sqrt{\pi/4-\theta}\right)$. Given the small window and our correlation length smaller than $10^2$, our numerical data could be either fitted with such a law (with $b=2.6$, data not shown), or with a comparable quality with a power law with a large exponent ($\simeq 4$).

\subsection{Global phase diagram}

\begin{figure*}[!htbp]
\includegraphics[width=0.8\linewidth,clip]{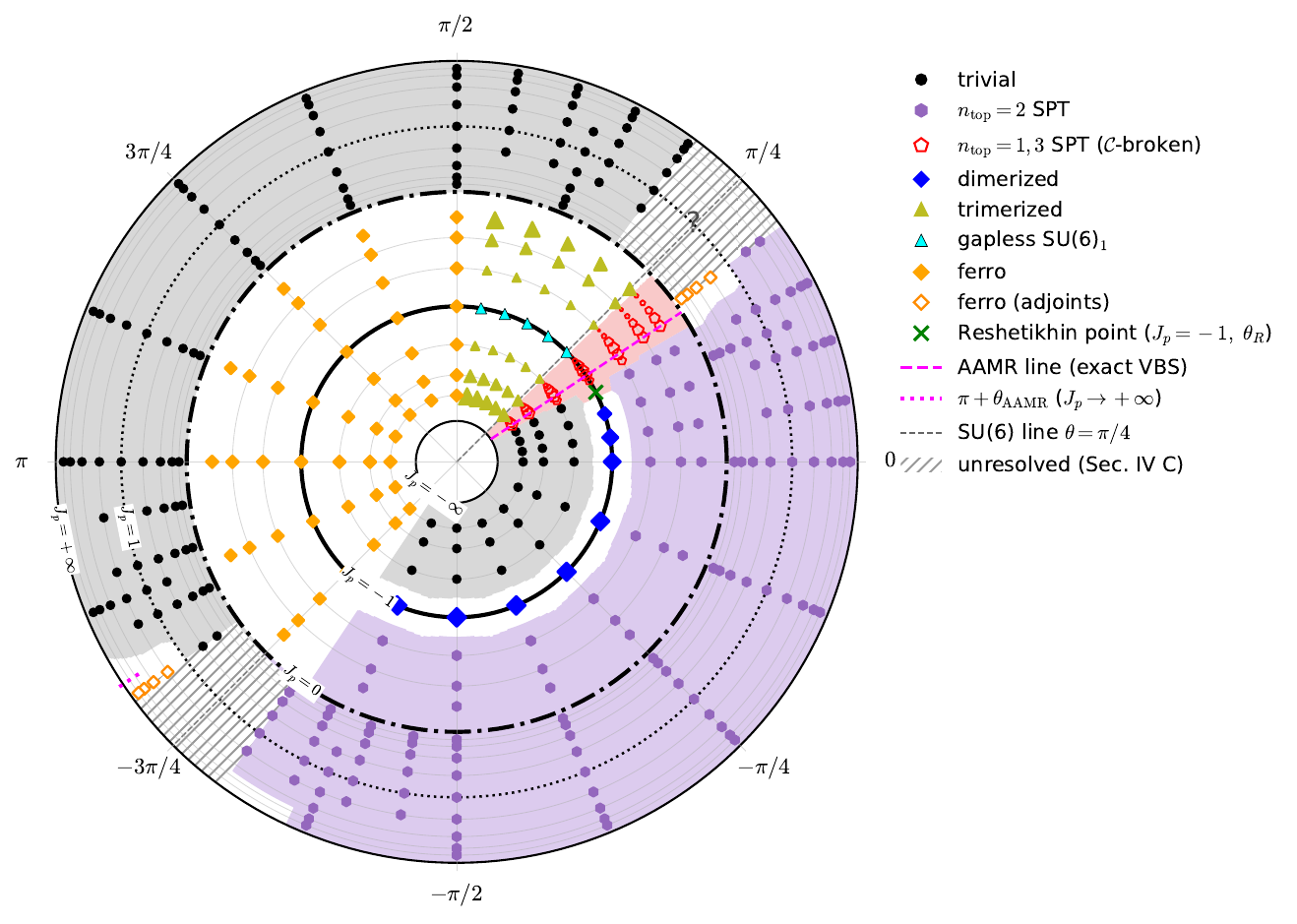}
\caption{Phase diagram obtained from iDMRG simulations as a function of $\theta$ (polar angle) and $J_p$ (radius). The radius
increases monotonically with $J_p$ (see the labelled circles $J_p=-\infty,-1,0,1,+\infty$) and is chosen such that the symmetries \eqref{eqn:symmetry-1} and \eqref{eqn:symmetry-2} are reflections about the $J_p=-1$ and $J_p=1$ circles (with $\theta\to\theta+\pi$ for the latter). Shaded areas roughly indicate the extent of the trivial (grey), $n_{\text{top}}=2$ (purple) and $n_{\text{top}}=1,3$ (red) phases. For the symmetry broken phases (dimerized, trimerized and ${\cal C}$-breaking), the symbols' sizes are proportional to the order-parameters amplitudes (trimerization taken at fixed $s=3$, which overestimates its $\chi\to\infty$ value, see Fig.~\ref{fig:dmrg_trimer}). The dashed ray is the $\SU(6)$ line $\theta=\pi/4$ and the dotted mark on the $J_p=+\infty$ circle is $\theta=\pi+\theta_{\text{AAMR}}$, where the trivial phase ends at strong coupling.
Open orange diamonds mark the ferromagnet of adjoints (exact energy, Sec.~\ref{sec:num_posJp}) for $J_p>1$ just below $5\pi/4$ and, by \eqref{eqn:symmetry-2}, for $J_p<1$ just below $\pi/4$.
In the hatched wedge ($J_p>0$ around $\theta=\pi/4$; its image under \eqref{eqn:symmetry-2} is the hatched wedge around $-3\pi/4$), where the effective SU(6) Heisenberg model in the rank-2 $\mathbf{21}$ predicts trimerization, no modulation of any kind is detected numerically (see Sec.~\ref{sec:num_su6_posJp}).}
\label{fig:dmrg_phasediag}
\end{figure*}

We have performed a systematic investigation of the phase diagram, except the ferromagnetic phase whose boundaries can be determined exactly. For all $(J_p,\theta)$ parameters, we need in principle to choose the appropriate virtual spaces (so-called $n_{\text{top}}=0,\ldots,3$ sectors), by minimizing the entanglement entropy for various sectors as done in Ref.~\onlinecite{Capponi-D-L-T-V-25} and also choose an appropriate unit cell for the simulation. We have found that a unit cell of 4 sites is sufficient for $-3\pi/4 < \theta < \pi/4$, while a unit cell of 6 sites is needed for $\pi/4 \leq \theta< \pi/2$. The latter case is expected due to SU(6) criticality where the dominant correlations have period 6.

By computing all relevant order parameters and checking the presence of $\PSU(4)$ SPT phases when using nontrivial virtual spaces, we can map out the full phase diagram in Fig.~\ref{fig:dmrg_phasediag}, confirming in particular the phase-structure predicted from the strong-coupling and symmetry analyses
in Sec.~\ref{sec:strongcoupling}, see Fig.~\ref{fig:PhaseDiag-BLBQ}.

For completeness, we now discuss the numerical data obtained in various phases, splitting the discussion depending on the sign of $J_p$ ($J_{p} = -1$ corresponds to the uniform chain).

\subsubsection{$J_p<0$}
\begin{figure}
\includegraphics[width=\linewidth,clip]{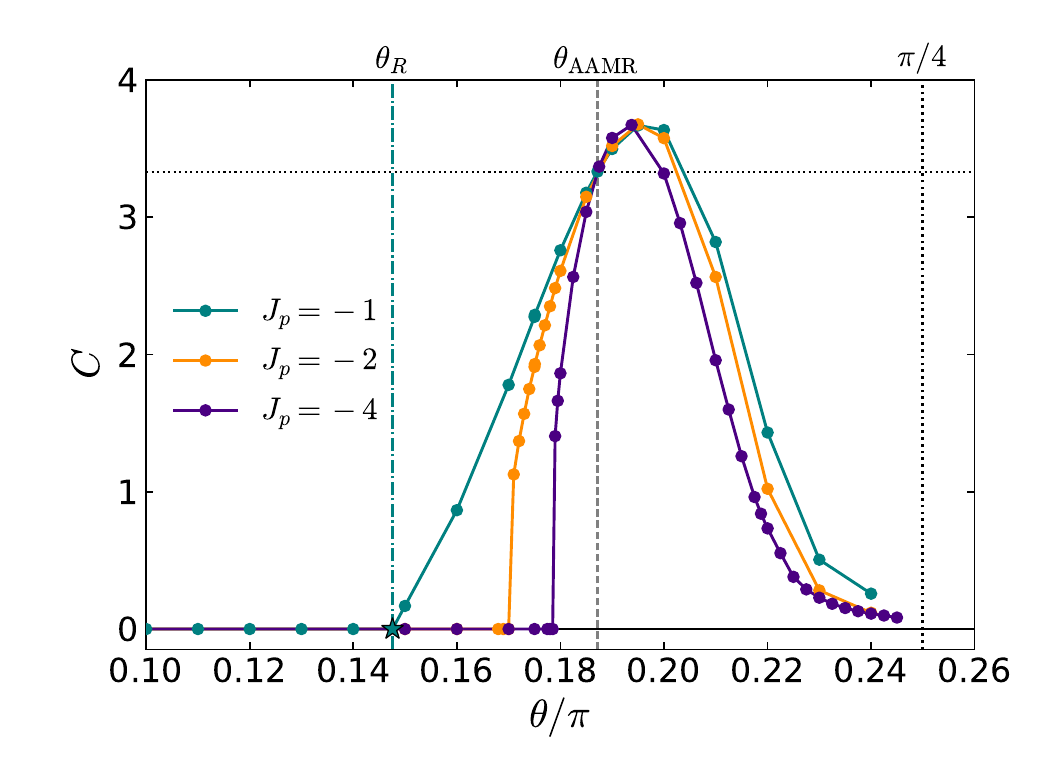}
\caption{${\cal C}$-breaking order parameter (\ref{Corderparameternum})  obtained from iDMRG for various $J_p<0$ as a function of $\theta$, $N_{\text{cell}}=4$. Vertical lines mark $\theta_{\text{R}}$ (dash-dotted), $\theta_{\text{AAMR}}$ (dashed) and $\theta=\pi/4$ (dotted); the horizontal dotted line is the exact AAMR value $C=10/3$. For $J_p=-1$, $C$ rises continuously from $\theta_{\text{R}}$ (star), whereas for $J_p=-2,-4$ it jumps at a larger $\theta$.}
\label{fig:dmrg_CVBS_vs_theta}
\end{figure}

\begin{figure}
\includegraphics[width=\linewidth,clip]{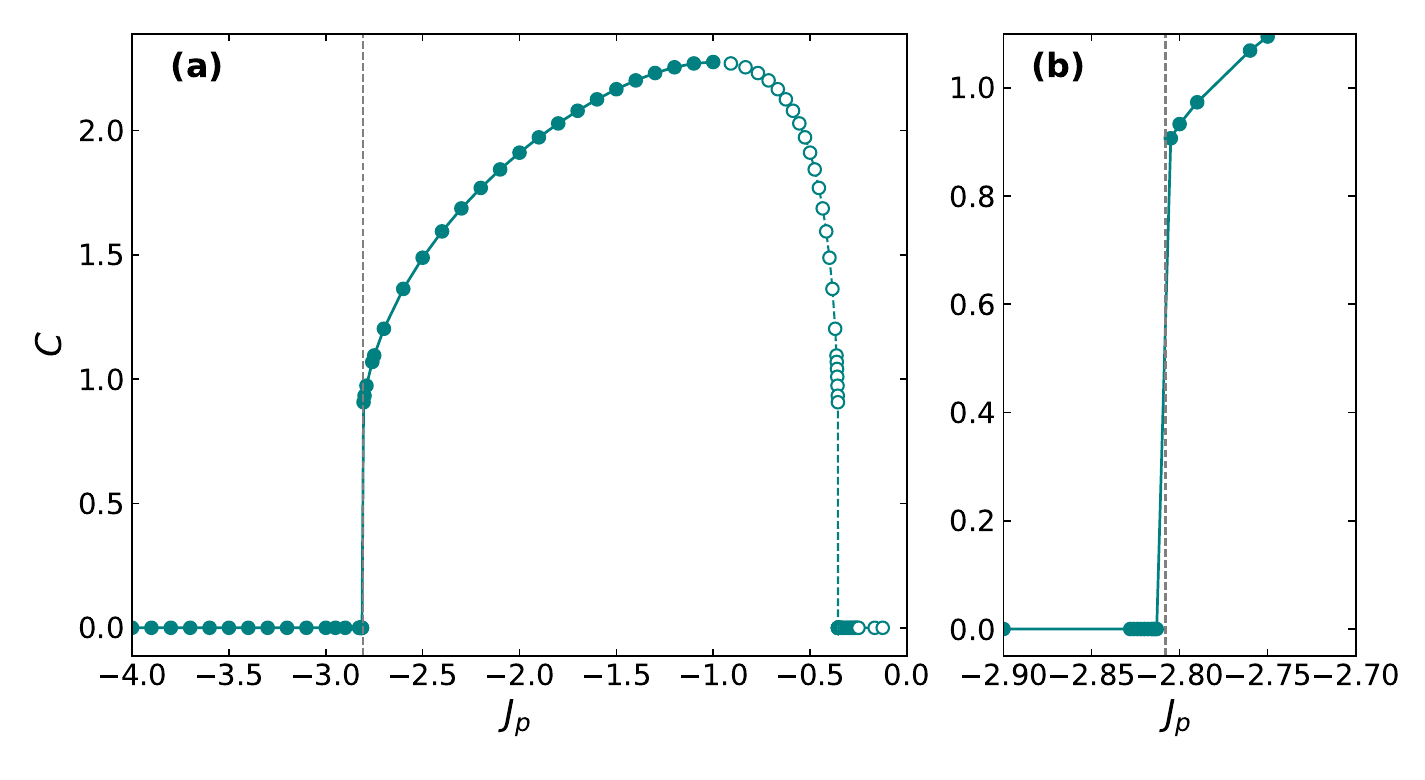}
\caption{${\cal C}$-breaking order parameter (\ref{Corderparameternum}) obtained from iDMRG vs $J_p$ at fixed $\theta=0.175\pi$, $N_{\text{cell}}=4$. (a) Numerical data show a wide nonzero region; the reflected branch is obtained from the exact symmetry $J_p \to 1/J_p$. (b) The sharp jump indicates a first-order transition close to $J_p^c \simeq -2.81$. }
\label{fig:dmrg_CVBS_vs_Jp}
\end{figure}

In Fig.~\ref{fig:dmrg_CVBS_vs_theta}, we plot the ${\cal C}$-breaking order parameter $C$ \eqref{Corderparameternum} as a function of $\theta$ at several fixed $J_p<0$. Except for the uniform chain $J_p=-1$ where the transition at the integrable Reshetikhin point $\theta_{\text{R}}$ is continuous (see Sec.~\ref{sec:oddN1}), we find that otherwise, the data are more compatible with the first-order behavior having a sharp jump of the order parameter discussed in Sec.~\ref{sec:majorana}.
Note that at $\theta=\theta_{\text{AAMR}}$, we recover the exact value $C=10/3$ in the uniform AAMR model \cite{Affleck-A-M-R-91} for all $J_p \,(<0)$.
This is because the AAMR states in Fig.~\ref{fig:AAMR-on-Hida} remain the exact ground states as far as $J_{p}<0$ due to the frustration-free property.
The first-order nature of this transition can also be observed at fixed $\theta =0.175\pi \, (< \theta_{\text{AAMR}})$ as a function of $J_p$, see Fig.~\ref{fig:dmrg_CVBS_vs_Jp}.


\begin{figure}
\includegraphics[width=\linewidth,clip]{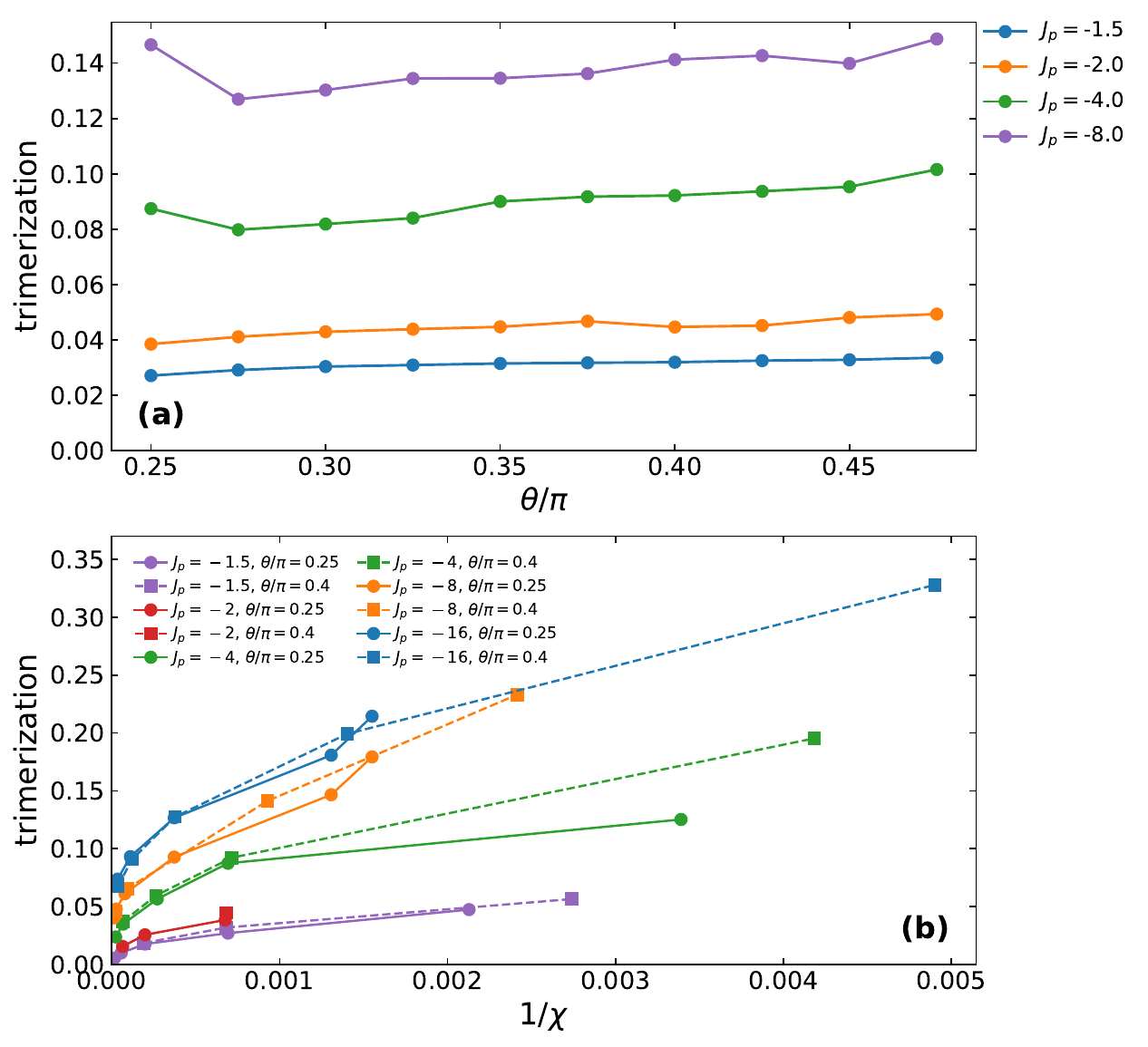}
\caption{Trimerization measured from iDMRG for various $J_p<0$, $N_\mathrm{cell}=6$.
(a) Order parameter vs $\theta$ at fixed accuracy $s=3.5$. (b) Scaling vs $1/\chi$
at $\theta/\pi=0.25$ (circles, solid) and $0.4$ (squares, dashed) for each $J_p$.}
\label{fig:dmrg_trimer}
\end{figure}

\begin{figure}
\includegraphics[width=\linewidth,clip]{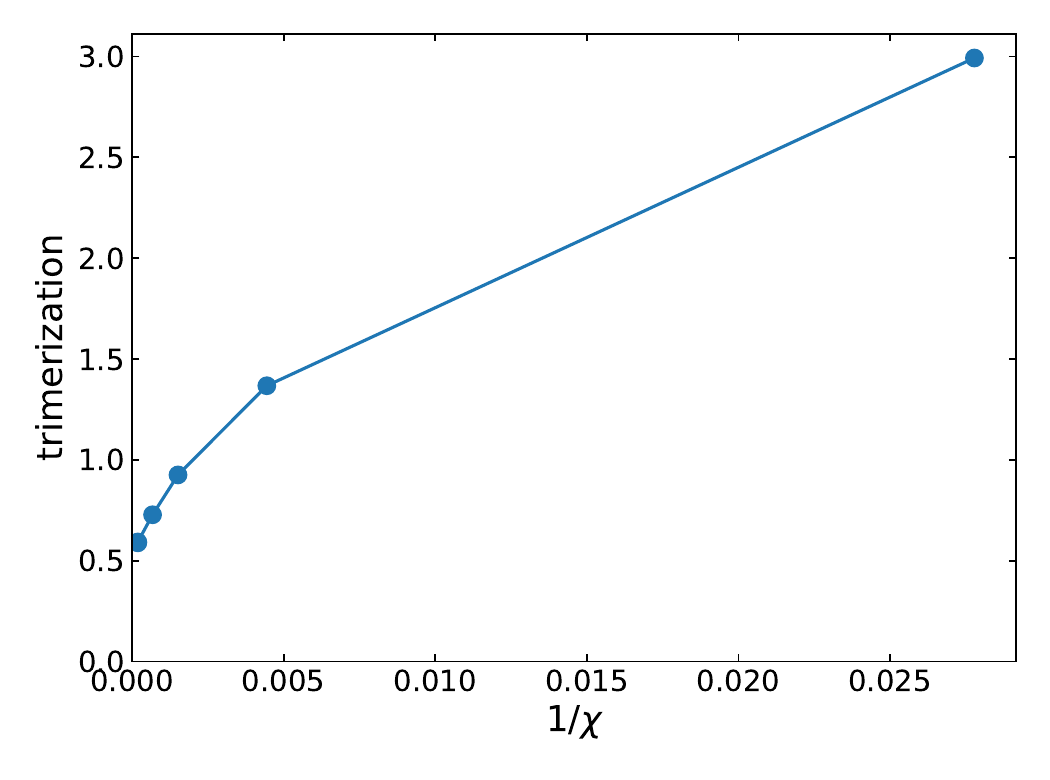}
\caption{Trimerization measured from iDMRG on the SU(6) Heisenberg chain in the
$\mathbf{15}$ irrep (effective model for $\theta=\pi/4$, $J_p\to-\infty$).
The extrapolation vs $1/\chi$ is compatible with a finite value, hence a trimerized
phase.}
\label{fig:dmrg_trimer_su6_15rep}
\end{figure}

For $\theta>\pi/4$, we have used a unit cell of 6 sites, as already discussed for the uniform chain $J_p=-1$, and measured the trimerization modulation of the $J$ bonds, see Fig.~\ref{fig:dmrg_trimer}. Since the trimerization amplitude decreases when increasing the accuracy $s$, we have attempted some scaling with $\chi$ in Fig.~\ref{fig:dmrg_trimer}(b): the extrapolations seem to indicate a finite modulation, at least for large $|J_p|$. In order to strengthen these results, we have directly simulated the effective model for $\theta=\pi/4$ and $J_p \rightarrow -\infty$, which is an SU(6) Heisenberg model in the antisymmetric 2-box ($\,{\tiny \yng(1,1)}\,$) representation
$\mathbf{15}$, using the full SU(6) symmetry. Because of the large number of irreps in
the computations, we were limited to $s \simeq 4$, but the trimerization order parameter
extrapolates linearly in $1/\chi$ to a  finite value, see
Fig.~\ref{fig:dmrg_trimer_su6_15rep}; moreover, the entanglement entropy saturates as a
function of $\xi$, which is the behavior of a gapped phase, not a critical one (data
not shown). In conclusion, we are confident that there is a finite region of trimerized ground states in
the phase diagram for $J_p<-1$, probably stable from $J_{p}\to - \infty$ up to the uniform line $J_p=-1$ ($\theta \geq \pi/4$), where the $\SU(6)_{1}$ criticality is expected, as predicted by the field theory approach in Sec.~\ref{sec:trimerization-by-QFT}.

\begin{figure}
\includegraphics[width=\linewidth,clip]{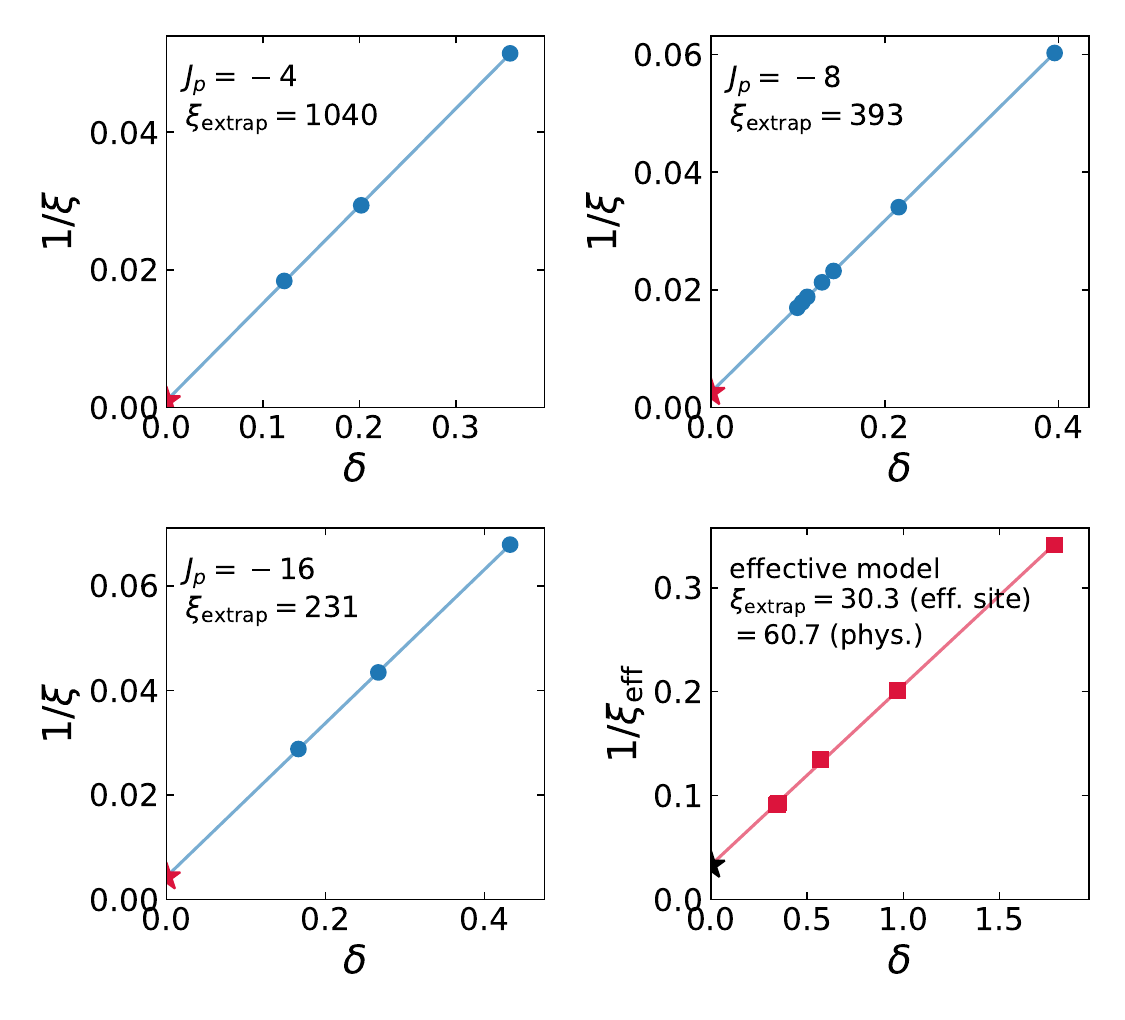}
\caption{Extrapolation of the inverse correlation length $1/\xi$ vs the transfer-matrix
gap $\delta$, along the SU(6) line ($\theta=\pi/4$), $N_{\text{cell}} =6$, for
$J_p=-4,-8,-16$ (circles) and for the effective SU(6) $\mathbf{15}$-irrep model
(squares, bottom right); the stars mark the
extrapolated values $\xi_{\text{extrap}}$.}
\label{fig:dmrg_xi_su6}
\end{figure}

We also plot in Fig.~\ref{fig:dmrg_xi_su6} the correlation length along the $\SU(6)$ line
$\theta=\pi/4$ for $J_p<-1$, using the extrapolation vs the second gap $\delta$ of the transfer
matrix spectrum~\cite{Rams2018,Capponi-D-L-T-V-25}.
Although $\xi$ grows very fast when approaching the integrable $\SU(6)$ Sutherland model ($J_p=-1$), the data agree with a finite value obtained for large enough $|J_p|$, consistent with the gapped trimerized phase found above and with the
effective $\mathbf{15}$ model.

\subsubsection{$J_p>0$}
\label{sec:num_posJp}
\begin{figure}
\includegraphics[width=\linewidth,clip]{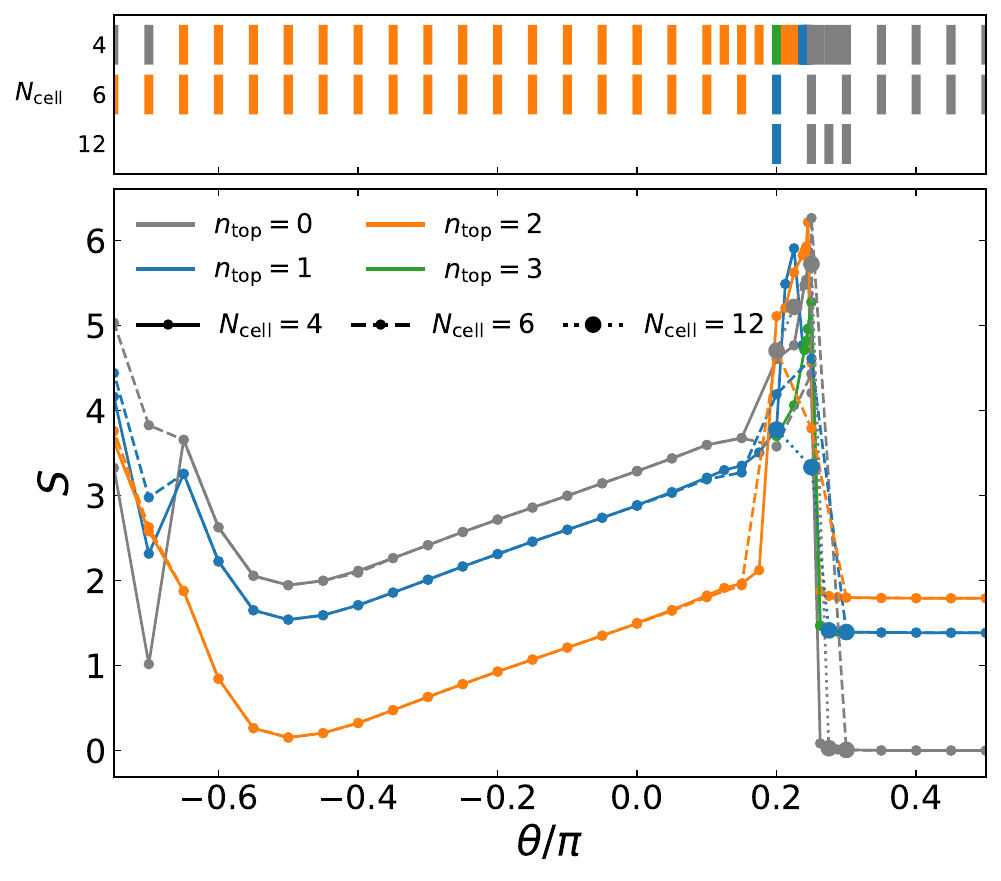}
\caption{Best MPS obtained in each virtual sector $n_{\text{top}} =0,1,2,3$ vs $\theta$ at $J_p=8$, $N_{\text{cell}}=4,6,12$ (line style). Top: optimal sector for each $N_{\text{cell}}$; the energies of the different sectors coincide within $10^{-8}$ per site over most of the range, so that the optimal sector is the one with the lowest entanglement entropy. Bottom: entanglement entropy. For  $\theta\lesssim 0.15\pi$ the $n_{\text{top}}=2$ sector is optimal, and the trivial one for $\theta\ge\pi/4$; the entropy peak marks the
$\SU(6)$ line $\theta=\pi/4$ (Sec.~\ref{sec:num_su6_posJp}).}
\label{fig:dmrg_posJp_sectors}
\end{figure}

We have simulated various positive $J_p=1$, $2$, $4$, $8$, and $16$ as a function of $\theta$, each time choosing the appropriate $n_{\text{top}}=0,1,2,3$  sector (see above).
For $\theta \lesssim 0.15\pi$, the different sectors are degenerate in energy within our accuracy, while the $n_{\text{top}}=
2$ sector has by far the lowest entanglement entropy (see Fig. \ref{fig:dmrg_posJp_sectors}), which
convincingly indicates the stability of the $n_{\text{top}}=2$ $\PSU(4)$  SPT phase, as expected from
the strong-coupling argument of Sec.~\ref{sec:possible-SPTs}: this is the Hida-like
realization of the $n_{\text{top}}=2$ $\PSU(4)$ SPT phase found in the $\mathbf{20}$ Heisenberg chain \eqref{eqn:SU4-20-Heisenberg} \cite{Nonne-M-C-L-T-13}.
The phase extends down to the smallest couplings we
simulated ($J_p=1$), consistent with the symmetry \eqref{eqn:symmetry-2} and the $J_p\to 0^+$ perturbative argument, but at $J_p\lesssim1$ it ends before $\theta=\pi/4$: at $J_p=1$ its energy crosses that of the ferromagnet of adjoints at $\theta\simeq0.2\pi$, and for $J_p<1$ the latter occupies the image under \eqref{eqn:symmetry-2} of the window $\pi+\theta_{\text{AAMR}}\lesssim\theta<5\pi/4$ discussed below.

For $\pi/4<\theta<\pi+\theta_{\text{AAMR}}$, the ground state is always found in the trivial sector, with uniform bond energies
(on the $J_{p}$ bonds) and short correlation length, in agreement with a featureless dimer singlet phase on the $J_p$ bonds (see the phase ``trivial" in Fig.~\ref{fig:PhaseDiag-BLBQ}), as predicted in Sec.~\ref{sec:known-phases}. This allows us to complete a large part of the global phase diagram shown in Fig.~\ref{fig:dmrg_phasediag} (see the filled black dots).

Beyond $\pi+\theta_{\text{AAMR}}$, where the adjoint is formed on the $J_p$ bonds (second region of Sec.~\ref{sec:possible-SPTs}), our $\SU(4)$-symmetric simulations do not converge for $\theta<5\pi/4$ (bond dimension above $10^4$). The reason is that the ground state is ferromagnetic there: in the sector of maximal adjoint weight the model reduces to an alternating spin-1/2 Heisenberg chain, which gives the energy of this ferromagnet of adjoints exactly, and it lies below our best MPS energies in the whole window. Exact diagonalizations of periodic chains of 6, 8 and 10 sites confirm that the ground state belongs to the maximal multiplet from $\theta\simeq 1.188\pi$ ($J_p=16$), $1.189\pi$ ($J_p=8$), $1.190\pi$ ($J_p=4$) or $1.193\pi$ ($J_p=2$), i.e. from a level crossing with
 the trivial phase which approaches $\pi+\theta_{\text{AAMR}}$ as $1/J_p$, up to the $\SU(6)$ point $\theta=5\pi/4$ ($\equiv -3\pi/4$). This ferromagnet is distinct from the one found for $J_p<0$ and $\pi/2<\theta<5\pi/4$ (Sec.~\ref{sec:known-phases}): there every bond is in the $\mathbf{20}$ and the ground state belongs to the fully symmetric multiplet, whereas here the $J_p$ bonds are in the adjoint and the ground state belongs to the largest multiplet that can be built from these adjoints. Both terminate at the same $\SU(6)$ point. For $\theta>5\pi/4$, we find a narrow spontaneously dimerized phase, in which the two $J$ bonds of the unit cell become inequivalent, and then by the uniform $n_{\text{top}}=2$ phase. Discussions close to the $\theta=\pi/4$ line
 [$\SU(6)$-line; see Fig.~\ref{fig:PhaseDiag-BLBQ}] become much more difficult with a larger difficulty to locate the optimal $n_{\text{top}}$ sector and much larger entanglement entropy (see Fig. \ref{fig:dmrg_posJp_sectors}), which prevents us from  concluding on the phases there, see below for a more detailed discussion.

\subsection{\boldmath{$\SU(6)$} line \boldmath{$\theta=\pi/4$} for \boldmath{$J_p>0$}}
\label{sec:num_su6_posJp}
For large positive $J_p$ at $\theta=\pi/4$, the system is effectively described by the
SU(6) Heisenberg model \eqref{eqn:SU6-large-Jp-Heisenberg} in the \emph{symmetric}
rank-2 representation $\mathbf{21}$ (${\tiny \yng(2)}$), for which arguments \cite{Yao-H-O-19,Wamer-L-M-A-20} based on mixed anomalies and the flag-manifold sigma model predict a trimerized ground state, as in the $\mathbf{15}$ ($\,{\tiny \yng(1,1)}\,$) case realized at $J_p<0$ (see Table~\ref{tab:SU6-large-Jp-Heisenberg}).
We have measured a potential trimerization order parameter for various $J_p$ but could not find any significant signal, e.g. for $J_p=8$, the modulation remains below $10^{-5}$ even when using a huge $\chi=164,949$.

Following this negative result, we have also directly simulated the effective SU(6) Heisenberg model \eqref{eqn:SU6-large-Jp-Heisenberg} in the $\mathbf{21}$ irrep (same strategy as applied for $J_p<0$). There also, the simulations are extremely difficult with $\chi$ increasing very fast: we could reach $\chi \simeq 55,000$, which corresponds to keeping Schmidt values down to $10^{-4}$ only ($s=4$)  that does not allow a firm conclusion on the ground state.
For this reason, we do not conclude about the nature of the phase along this line and in its vicinity in the numerical phase diagram (Fig.~\ref{fig:dmrg_phasediag}). At the current stage, our numerical data point to a translation-invariant state, and further numerics will need novel ideas to go beyond this wall.

\section{Conclusion}
\label{sec:conclusion}

We have studied a bond-alternating $\SU(4)$ bilinear-biquadratic spin chain in the ${\bf 6}$ irrep (a fully antisymmetric self-conjugate representation),
which extends the Hida construction of the $\SO(3)$-protected Haldane phase in terms of spin-1/2 degrees of freedom to 1D SPT phases protected by PSU(4) symmetry. Combining symmetry arguments, two complementary low-energy effective field theories built around the integrable Reshetikhin and Sutherland points, and extensive iDMRG simulations implementing the full non-abelian $\SU(4)$ symmetry, we have mapped out most of the $(J_p,\theta)$ phase diagram of the model which turns out to be very rich (see Figs.~\ref{fig:PhaseDiag-BLBQ} and \ref{fig:dmrg_phasediag}).

In stark contrast to SO(3), for which there is a unique non-trivial SPT phase,  the group-cohomology classification of 1D SPT phases allows three distinct non-trivial  $\PSU(4)$ SPT phases. Extending the Hida construction to higher symmetry requires identifying both the appropriate local degrees of freedom and the form of the interaction to describe all or only a subset of the SPT phases. In the case of $\PSU(4)$, we have shown that considering the self-conjugate ${\bf 6}$ irrep together with a bond-alternating bilinear-biquadratic interaction provides a simple unifying description of all the four types of the $\PSU(4)$ SPT phases allowed by the
classification of Ref.~\onlinecite{Duivenvoorden-Q-13}.
Specifically, we found a fairly large region in which the $n_{\text{top}}=2$ SPT phase is stabilized and a small $\mathcal{C}$-breaking
phase which is identified, within the Hida construction, as the $n_{\text{top}}=1,3$ phases, as well as
one trivial singlet phase without edge states in which the $J_{p}$ bonds are dominantly occupied by singlets.

A major qualitative difference from the spin-1/2 Hida construction concerns the nature of the transitions between the SPT and trivial phases. Whereas the Haldane-to-trivial transition of the $\SU(2)$ chain is always continuous [see Fig.~\ref{fig:Hida}(b)], we found here that the transition on the uniform line $J_{p}= -1$ from a trivial phase to the $n_{\text{top}}=2$ SPT one (with self-conjugate edge states) is generically \emph{first-order} (Fig.~\ref{fig:PhaseDiag-EFT}), becoming continuous only at the integrable Reshetikhin point $\theta=\theta_{\text{R}}$, where it is described by an $\SU(4)_1$ CFT with the correlation length exponent $\nu=1$ as confirmed numerically (see Fig.~\ref{fig:dmrg_uniform}).

Away from the uniform line $J_p=-1$, the two other phase transitions (from the $n_{\text{top}}=1,3$ SPT phase to the trivial one and to $n_{\text{top}}=2$ SPT; see Fig.~\ref{fig:PhaseDiag-EFT}) are sharply first order, 
as suggested by the field-theoretical arguments and the jump of the ${\cal C}$-breaking order parameter at fixed $\theta$ (Fig.~\ref{fig:dmrg_CVBS_vs_Jp}) or its
abrupt onset at fixed $J_p$ (Fig.~\ref{fig:dmrg_CVBS_vs_theta}).

Our numerical simulations also uncovered the existence of an extended SU(6)$_1$ critical phase with central charge $c=5$ in the {\em entire} region $\pi/4\leq \theta <\pi/2$ of the uniform chain ($J_{p}=-1$) (see Fig.~\ref{fig:dmrg_entropy}), a feature which was overlooked in the original study of Ref.~\onlinecite{Affleck-A-M-R-91} and tentatively argued in Ref. \onlinecite{Cai-J-Z-25}, whose smaller
accessible bond dimension and correspondingly less accurate fits could not check the central charge with sufficient accuracy.

Along the $\theta=\pi/4$ line, where the model has a larger microscopic $\SU(6)$ symmetry, we have confirmed a strong asymmetry depending on the sign of $J_p$. For $- J_p > 0$, the strong bonds project onto the antisymmetric $\mathbf{15}$ irrep, and we establish a genuine trimerized phase: the bond energy modulation extrapolates to a finite value as $\chi\to\infty$ (Fig.~\ref{fig:dmrg_trimer}), consistent with an independent simulation
of the effective $\mathbf{15}$-irrep $\SU(6)$ Heisenberg chain
(Fig.~\ref{fig:dmrg_trimer_su6_15rep}), all parameters having correlation
lengths that remain finite (Fig.~\ref{fig:dmrg_xi_su6}).
For $- J_p < 0$, on the other hand, the strong bonds project now onto the symmetric $\mathbf{21}$ irrep, for which flag-manifold sigma-model arguments
\cite{Yao-H-O-19,Wamer-L-M-A-20} predict trimerization; yet, even using state-of-the-art numerical simulations (different unit cells, use of nonabelian symmetries allowing to reach $\chi\simeq 160,000$ bond dimension etc.), we could only find a translation-invariant ground state. The entanglement entropy of the
effective $\mathbf{21}$ chain keeps growing with $\chi$, without sign of
saturation, even though the measured correlation length stays short, which leaves the gapped-versus-gapless nature of this line an  open question that we leave for future work.

More broadly, this work demonstrates that the full SPT content expected on symmetry grounds for a $\PSU(4)$ spin chain can already be realized starting from a single local multiplet defined on the $J_{p}$ bonds, in the same spirit as the original
Hida construction. The natural next step is the $\SU(N)$ generalization of this dimerization scheme for general even $N$,
where the same strategy could give direct access  to $\PSU(N)$ SPT phases.

Let us finally mention that a similar $\SU(4)$ BLBQ model in the self-conjugate antisymmetric irrep ($\mathbf{6}$) has also been studied in two
dimensions~\cite{Paramekanti2007,Gauthe2020,Patil2022,Schwab2023}, where it has been argued to stabilize some exotic phases, e.g. valence bond crystals, disordered spin liquids or spin-nematic. It would be interesting to understand whether any of the one-dimensional physics studied here, in particular the nature of phase transitions, leaves a trace in the two-dimensional phase diagram.

\begin{acknowledgments}
We would like to thank Yohei Fuji, Lukas Devos and Hong-Hao Tu for very useful discussions.
We would like to thank CNRS for the financial support (grant CNRS IRP EXQMS).
S.C. acknowledges the use of HPC resources from CALMIP (Grant No. 2026-P0677) and GENCI (Project No. A0190500225),
and K.T. is supported in part by JSPS KAKENHI Grant No.~26K06942.
\end{acknowledgments}

\appendix

\section{Majorana-description of the edges states of the \boldmath{$\mathcal{C}$}-breaking phase}
\label{sec:AppendixB}
The $\mathcal{C}$-breaking phase displays an interesting edge-state structure when the chain is semi-infinite with an open-boundary condition on $x=0$. In this Appendix, we describe these edges states by means of the Majorana approach
of Sec. \ref{sec:majorana}. The Hamiltonian in this geometry related to the Hamiltonian density (\ref{majoadjoint}) reads as follows:
\begin{equation}
H_{\text{M}}  =
\frac{1}{2} \int_{0}^{\infty} dx \;\sum_{a=1}^{6}
\Psi^{a} \left(x\right)^{\mathrm{T}} \left( -i v \sigma_3 \partial_x +
m \sigma_2 \right) \Psi^{a} \left(x\right),
\label{hamtoy}
\end{equation}
where $\sigma_i$ are the usual Pauli matrices and
\begin{equation}
\Psi^{a} \left(x\right) =
\left(\begin{array}{c} \xi^{a}_{\text{R}} \left(x\right) \\
\xi^{a}_{\text{L}} \left(x\right) \end{array} \right).
\end{equation}
In our convention, the Majorana fermions are subject to the following boundary condition on $x=0$:
\begin{equation}
\xi^{a}_{\text{R}}  \left(0\right) = -\xi^{a}_{\text{L}}  \left(0\right) ,
\label{BC}
\end{equation}
for all $a=1, \ldots, 6$.
The Hamiltonian (\ref{hamtoy}) is exactly-solvable being quadratic in terms of the fermions. In this  semi-infinite geometry,
Majorana edge states can appear for a special sign of the mass $m$ as in the semi-infinite two-leg spin ladder and
SO(5) Heisenberg spin chain in the vectorial representation
\cite{Lecheminant-O-02,Alet-C-N-L-M-11} .
 A zero-energy eigenvector of the Hamiltonian (\ref{hamtoy}) is a normalizable solution of the equations:
\begin{equation}
\left\{\begin{array}{c}
v \partial_x \xi^{a}_{\text{R}}  + m \xi^{a}_{\text{L}} = 0 , \\
v \partial_x \xi^{a}_{\text{L}}  + m \xi^{a}_{\text{R}} = 0 . \end{array}\right.
\label{zeroenergycond}
\end{equation}
In this respect, when $m < 0$, model (\ref{hamtoy})  with the boundary-condition (\ref{BC}) admits six exponentially Majorana localized states:
$\xi^{a}_{\text{R}} (x)  = - \xi^{a}_{\text{L}} (x) = \sqrt{-m/v} \; e^{m x/v }  \eta^a,$ with the normalization $\{\eta^a,  \eta^b \} =  \delta^{ab}$.   In contrast, the dimerized phase with $m>0$ does not harbor zero-Majorana modes.
The six Majorana zero-modes span a Hilbert space of dimension $8$ that can be understood by introducing three complex fermions $c_{1,2,3}$, built from these six Majorana fermions. The eight states are:
$\ket{0}$, $c^{\dagger}_{a} \ket{0}\, (a=1,2,3)$, $c^{\dagger}_{1} c^{\dagger}_{2} \ket{0}$, $c^{\dagger}_{1} c^{\dagger}_{3} \ket{0}$,
$c^{\dagger}_{2} c^{\dagger}_{3} \ket{0}$, and $c^{\dagger}_{1} c^{\dagger}_{2}c^{\dagger}_{3} \ket{0}$.
These Majorana zero-modes, which obey a Clifford algebra, realize the two four-dimensional spinor representations of  the
$\SO(6)$ group,  which are exchanged by the charge conjugation $\mathcal{C}$. Let us introduce the following operator made of the Majorana zero-modes:
\begin{equation}
\Gamma^{ab} = -i \eta^a \eta^b .
\label{spinorep}
\end{equation}
we have $\Gamma^{ab} = - \Gamma^{ba} = (\Gamma^{ab})^{\dagger}$ and they satisfy the SO(6) Lie algebra with commutation relations:
\begin{equation}
\left[\Gamma^{ab}, \Gamma^{cd} \right] = i \left( \delta^{ac} \Gamma^{bd} + \delta^{bd} \Gamma^{ac}
- \delta^{ad} \Gamma^{bc} - \delta^{bc} \Gamma^{ad}\right).
\label{sonlieagelbra}
\end{equation}
The six zero-Majorana modes lead to the fifteen generators $\Gamma^{ab}$  of $\SO(6)$ that define an $\SO(6)$ matrix-representation of dimension 8. The latter representation is not irreducible but can be written in diagonal form with  two independent blocks of $4 {\times}4$ matrices which are the two spinor representations of $\SO(6)$. Indeed, we introduce the following operator which is built from the product of all Majorana zero-modes:
\begin{equation}
\Gamma_7 =  8 i  \prod_{a=1}^{6} \eta^a ,
\label{gamma7}
\end{equation}
with $\Gamma_7^{\dagger} = \Gamma_7$ and $\Gamma^2_7= 1$. The important point is that the operator (\ref{gamma7}) commute with all $\SO(6)$ $\Gamma^{ab}$ generators (\ref{spinorep}): $\left[\Gamma_7, \Gamma^{ab} \right] = 0$ for all $a$ and $b$ ($1 \le a < b \le 6)$. The spinor and its conjugate representations are then defined by considering the following projection operator:
\begin{equation}
P_{\pm} =  \frac{1 \pm  \Gamma_7}{2},
\label{projec}
\end{equation}
which satisfies: $P^2_{\pm} = P_{\pm}$, $P_{\pm}  P_{\mp}  = 0$, and $P_{+}  + P_{-}  = 1$.
We have thus an orthonormal projector systems which enables to define two $\SO(6)$ spinor representations of dimension 4 related by the charge conjugation symmetry. In the SU(4) language, they correspond to the fundamental ($\bf 4$) and
antifundamental (${\bar {\bf 4}})$ representations. The two $\mathcal{C}$-breaking ground states thus display  edge states which are related by the charge conjugation $\mathcal{C}$. In this semi-infinite geometry, one of the two degenerate ground-state hosts an edge state transforming in the  $\bf 4$ representation of SU(4),  while the other, related to it by the charge conjugation, features an edge state in the conjugate ${\bar {\bf 4}}$ representation (see Fig. \ref{fig:AAMR-on-Hida}).

\section{Ground-state degeneracy of the \boldmath{$\SU(N)$} sine-Gordon models}
\label{sec:Appendix-GSD}

As we have seen in Sec.~\ref{sec:contlimitmodel2SU(6)-uniform}, the low-energy effective Hamiltonian \eqref{BLBQSU(6)IR} has two-fold degenerate
ground states in the phase {\em gapped I}.
In this appendix, we quickly describe how the ground-state degeneracy is determined for general $N$ ($N=6$ is relevant in this paper)
in the strong-coupling limit.

To this end, it is convenient to work with the following bosonized expressions respectively for $g_{1}= - g_{2}$ ({\em gapped I})
and $g_{1} = g_{2}$ ({\em gapped II})
\begin{subequations}
\begin{align}
\begin{split}
\mathcal{H}^{\text{(I)}}  =&  \sum_{r=1}^{N-1}\frac{\tilde{v}}{2} \left[
\frac{1}{K}(\partial_{x} \Phi^{(r)}_{\text{s}})^{2}+
K (\partial_{x} \Theta^{(r)}_{\text{s}} )^{2}
\right]   \\
& - \lambda^{\ast} \sum_{\vec{\alpha}\in\Delta^{+}}
: \cos\left(\sqrt{8\pi}\, \vec{\alpha}{\cdot}\vec{\Theta}_{\text{s}} \right) : \; ,
\end{split}
\label{eqn:eff-Ham-ray-I}
\\
\begin{split}
\mathcal{H}^{\text{(II)}} =& \sum_{r=1}^{N-1}\frac{\tilde{v}}{2} \left[
\frac{1}{K}(\partial_{x} \Phi^{(r)}_{\text{s}})^{2}+
K (\partial_{x} \Theta^{(r)}_{\text{s}})^{2}
\right]  \\
& -  \widetilde{\lambda}^{\ast} \sum_{\vec{\alpha}\in\Delta^{+}}
: \cos\left(\sqrt{8\pi}\, \vec{\alpha} {\cdot} \vec{\Phi}_{\text{s}} \right) :  \; ,
\end{split}
\label{eqn:eff-Ham-ray-II}
\end{align}
\end{subequations}
where $\Phi^{(r)}_{\text{s}}$ and $\Theta^{(r)}_{\text{s}}$ ($r=1,\ldots, N-1$) are free bosons (and their duals) obeying the commutation relations
$[ \Phi^{(r)}_{\text{s}}(x) , \partial_{y} \Theta^{(r^{\prime})}_{\text{s}}(y) ] =  i \delta_{r r^{\prime}} \delta(x-y)$,
and $\vec{\alpha}$ are the positive roots of $\SU(N)$.\footnote{%
We use the normalization such that the simple roots satisfy $|\vec{\alpha}_{j}| = 1$ ($j=1,\ldots,N-1$).}
The two positive coupling constants $\lambda^{\ast}$ and $\widetilde{\lambda}^{\ast}$ are proportional to $g_{1} - g_{2}$ and $g_{1} + g_{2}$, respectively.
The Luttinger-liquid parameter $K$ and the renormalized velocity $\tilde{v}$ are given respectively by:
\begin{equation}
K = \sqrt{ \frac{v-g_{2}/(4\pi)} {v+g_{2}/(4\pi)}} \; , \quad
\tilde{v} = \sqrt{v^{2}-\left( \frac{g_{2}}{4\pi} \right)^{2}}  \; .
\end{equation}

For the clarity of the argument, we first introduce $N$ species of Dirac fermions and then gap out the charge degree of freedom to extract
the relevant $\SU(N)$ part to realize \eqref{eqn:eff-Ham-ray-I} and \eqref{eqn:eff-Ham-ray-II}.
The $N$ Dirac fermions are bosonized using a set of scalar fields $\varphi_{i, \text{L/R}}$ ($i=1,\ldots, N$) as:
\begin{equation}
\begin{split}
 L_{i} \sim  e^{ - i \sqrt{4 \pi}\varphi_{i, \text{L}} } \, , \;\;
 R_{i} \sim  e^{ i \sqrt{4 \pi}\varphi_{i, \text{R}} }  \; ,
 \end{split}
\label{bosoabeleqApp}
\end{equation}
where $[\varphi_{i, \text{R}}, \varphi_{j, \text{L}} ] = i \delta_{ij}/4$.   By recombining these scalar fields, we define the ``charge'' boson $(\Phi_{\text{c}},
\Theta_{\text{c}})$ and the $\SU(N)$ ones $\{ \Phi_{\text{s}}^{(r)},  \Theta_{\text{s}}^{(r)} \}$ ($r =1,\ldots, N-1$):
\begin{equation}
\begin{split}
& \vec{\Phi} := ( \Phi_{\text{c}} ,  \Phi_{\text{s}}^{(1)}, \ldots,   \Phi_{\text{s}}^{(N-1)} )^{\text{T}} \; , \\
& \vec{\Theta} := (  \Theta_{\text{c}} ,  \Theta_{\text{s}}^{(1)} , \ldots,   \Theta_{\text{s}}^{(N-1)} )^{\text{T}} ,
\end{split}
\end{equation}
by the following transformation:
\begin{equation}
\begin{split}
\left(
\begin{array}{c}
\vec{\Phi} \\
\hline
\vec{\Theta}
\end{array}
\right)
= \left(
\begin{array}{c|c}
\mathcal{R} & \mathcal{R} \\
\hline
\mathcal{R} & - \mathcal{R}
\end{array}
\right)
\left(
\begin{array}{c}
\vec{\varphi}_{\text{L}} \\
\hline
\vec{\varphi}_{\text{R}}
\end{array}
\right)  \; ,
\end{split}
\label{eqn:orthogonal-tr}
\end{equation}
where the $N$-dimensional real orthogonal matrix $\mathcal{R}$ is defined using the $N$ weights $\{ \vec{\mu}_{i} \}$
in the defining representation as:
\begin{equation}
\begin{split}
& \mathcal{R} :=
\begin{pmatrix}
1/\sqrt{N} & 1/\sqrt{N} & \cdots & 1/\sqrt{N} \\
\sqrt{2} \vec{\mu}_{1} & \sqrt{2} \vec{\mu}_{2} & \cdots & \sqrt{2} \vec{\mu}_{N}
\end{pmatrix}
\\
& [ \vec{\mu}_{i}{\cdot} \vec{\mu}_{j} = (\delta_{ij} - 1/N) /2 \, , \;
\mathcal{R}^{\text{T}} \mathcal{R} = \mathbf{1} ] \; .
\end{split}
\end{equation}
\subsection{Gapped II}
Let us begin with the second case ({\em gapped II}), as the situation is simpler there.
In the strong-coupling limit, the cosine potential in \eqref{eqn:eff-Ham-ray-II} pins the values of $\{ \Phi_{\text{s}}^{(r)} \}$ to one of its minima
\begin{equation}
\begin{split}
& \vec{\Phi}_{\text{s}} = ( \Phi_{\text{s}}^{(1)}, \ldots,   \Phi_{\text{s}}^{(N-1)} )^{\text{T}} = m_{1} \vec{b}_{1} + \cdots + m_{N-1} \vec{b}_{N-1}   \\
& \quad (\vec{b}_{\alpha} := \sqrt{2\pi}\, \vec{\omega}_{\alpha} , \; m_{\alpha} \in \mathbb{Z}) \; ,
\end{split}
\label{eqn:potential-minima-as-wgt-lattice}
\end{equation}
where $\{ \vec{\omega}_{\alpha} \}$ ($\alpha=1,\ldots, N-1$) are the fundamental weights of $\SU(N)$
satisfying $\vec{\alpha}_{\mu} \cdot \vec{\omega}_{\nu}= \delta_{\mu\nu}$.
Note that this set of minima forms the weight lattice $\Lambda_{\text{W}}$ of $\SU(N)$ (up to the overall factor $\sqrt{2\pi}$).
However, these minima are not all physically inequivalent, as the bosonized expressions \eqref{eqn:eff-Ham-ray-I} and \eqref{eqn:eff-Ham-ray-II} contains
gauge-redundancy.

By Eq.~\eqref{eqn:orthogonal-tr}, the gauge-redundancy
\begin{equation}
\varphi_{i, \text{L/R}} \sim \varphi_{i, \text{L/R}} + \sqrt{\pi} \, n_{\text{L/R}}^{(i)} \quad (i=1,\ldots, N,  n_{\text{L/R}}^{(i)} \in \mathbb{Z} )
\end{equation}
in \eqref{bosoabeleqApp} carries over to that in the boson fields $\Phi_{\text{c}}$ and $\Phi_{\text{s}}^{(r)}$ ($r = 1,\ldots, N-1$)
\cite{Lecheminant-T-24}:
\begin{equation}
\begin{split}
& \Phi_{\text{s}}^{(r)}
\sim \Phi_{\text{s}}^{(r)} + \sqrt{2\pi}\,  \sum_{i =1}^{N} [\vec{\mu}_{i} ]_{r} (n^{(i)}_{\text{L}} + n^{(i)}_{\text{R}})  \; , \\
& \Phi_{\text{c}} \sim \Phi_{\text{c}} + \sqrt{\frac{\pi}{N}} \sum_{i =1}^{N} (n^{(i)}_{\text{L}} + n^{(i)}_{\text{R}}) \; .
\end{split}
\label{eqn:equivalance-ray-II}
\end{equation}
As we are considering only the $\SU(N)$ sector, we must restrict ourselves to $\{ n_{\text{L/R}}^{(i)} \}$ that do not alter $\Phi_{\text{c}}$, i.e.,
to those satisfying
\begin{equation}
\sum_{i =1}^{N} (n^{(i)}_{\text{L}} + n^{(i)}_{\text{R}})=0 \; .
\label{eqn:constraint}
\end{equation}

The point is that under the constraint \eqref{eqn:constraint}, the equivalence relation \eqref{eqn:equivalance-ray-II} forces us to identify  the points in the minima \eqref{eqn:potential-minima-as-wgt-lattice} that are connected to each other by translation by the root lattice $\Lambda_{\text{R}}$
(up to the factor $\sqrt{2\pi}$).
Therefore, the number of physically inequivalent ground states in the second phase ({\em gapped II}) is given by
\begin{equation}
\begin{split}
& | \Lambda_{\text{W}} / \Lambda_{\text{R}} | = (\text{\# of sites of $\Lambda_{\text{W}}$})/(\text{unit cell of $\Lambda_{\text{R}}$})  \\
& = | \mathbb{Z}_{N} | = N \; ,
\end{split}
\end{equation}
where we have used that $\Lambda_{\text{W}} / \Lambda_{\text{R}} \cong \mathbb{Z}_{N}$ in $\SU(N)$ \cite{difrancesco-m-s-book,Lemire-P-80}.
\subsection{Gapped I}
The argument goes similarly for the first phase ({\em gapped I}) with some complications.
Now the system takes its minima on the same weight lattice as \eqref{eqn:potential-minima-as-wgt-lattice}
\begin{equation}
\vec{\Theta}_{\text{s}}
= m_{1} \vec{b}_{1} + \cdots + m_{N-1} \vec{b}_{N-1}  \; ,
\label{eqn:potential-minima-as-wgt-lattice-2}
\end{equation}
and the equivalence relation \eqref{eqn:equivalance-ray-II} is replaced by
\begin{equation}
\begin{split}
& \Theta_{\text{s}}^{(r)} \sim \Theta_{\text{s}}^{(r)} + \sqrt{2\pi}\,  \sum_{i =1}^{N} [\vec{\mu}_{i} ]_{r} (n^{(i)}_{\text{L}} - n^{(i)}_{\text{R}}) \; ,  \\
& \sum_{i =1}^{N} (n^{(i)}_{\text{L}} + n^{(i)}_{\text{R}})=0
\quad (r=1,\ldots, N-1)  \; .
\end{split}
\label{eqn:equivalance-ray-I}
\end{equation}

Due to the sign flip $(n^{(i)}_{\text{L}} + n^{(i)}_{\text{R}}) \to (n^{(i)}_{\text{L}} - n^{(i)}_{\text{R}})$ in the first equation,
the equivalence relation for $\Theta_{\text{s}}^{(r)}$ now consists of two parts: (i) translation by the root lattice $\Lambda_{\text{R}}$,
and (ii) that by twice of the {\em weight} lattice $\Lambda_{\text{W}}$.
The first part gives the same counting as the previous case, i.e., restricts physically inequivalent ground states to $\Lambda_{\text{W}}/\Lambda_{\text{R}}$.
The second introduces further identification by translation by $2\Lambda_{\text{W}}/\Lambda_{\text{R}}$.
Therefore, the ground-state degeneracy in the first phase ({\em gapped I}) is parity-$N$ dependent and given by:
\begin{equation}
\begin{split}
& \left| \left(\Lambda_{\text{W}}/\Lambda_{\text{R}} \right) / \left( 2 \Lambda_{\text{W}}/\Lambda_{\text{R}} \right) \right|
= | \mathbb{Z}_{N} / (2 \mathbb{Z}_{N} ) |  \\
& =
\begin{cases}
1  & \text{when $N=$ odd}  \\
2  & \text{when $N=$ even}  \; .
\end{cases}
\end{split}
\end{equation}
As has been mentioned in Sec.~\ref{sec:contlimitmodel2SU(6)-uniform}, when $N=6$, we have two-fold degenerate ground states
in the Hamiltonian \eqref{eqn:eff-Ham-ray-I}, while for its duality partner \eqref{eqn:eff-Ham-ray-II}, the ground-state degeneracy is $N=6$.
\end{document}